\documentclass[11pt,a4paper]{article}
\usepackage{amsmath,amsthm,amssymb}
\usepackage[margin=1in]{geometry}
\usepackage{microtype}
\usepackage{xcolor}
\usepackage{graphicx}
\definecolor{paperlink}{RGB}{0,0,114}
\usepackage{hyperref}
\hypersetup{colorlinks=true,linktoc=all,
  linkcolor=paperlink,citecolor=paperlink,urlcolor=paperlink}
\usepackage{enumitem}
\setlist[itemize]{leftmargin=2em,itemsep=0.25em,topsep=0.35em}
\setlist[enumerate]{leftmargin=2.25em,itemsep=0.25em,topsep=0.35em}
\usepackage{fancyhdr}
\numberwithin{equation}{section}
\date{}

\theoremstyle{plain}
\newtheorem{theorem}{Theorem}[section]
\newtheorem{proposition}[theorem]{Proposition}
\newtheorem{lemma}[theorem]{Lemma}
\newtheorem{corollary}[theorem]{Corollary}
\newtheorem{maintheorem}{Theorem}

\newtheorem{definition}[theorem]{Definition}
\newtheorem{example}[theorem]{Example}

\theoremstyle{remark}
\newtheorem{remark}[theorem]{Remark}

\newcommand{\R}{\mathbb R}
\newcommand{\C}{\mathbb C}
\newcommand{\Z}{\mathbb Z}

\newcommand{\eps}{\varepsilon}
\newcommand{\norm}[1]{\lVert #1\rVert}
\newcommand{\Norm}[1]{\Bigl\lVert #1\Bigr\rVert}
\newcommand{\ip}[2]{\langle #1,#2\rangle}
\newcommand{\CUT}{\mathrm{CUT}}
\newcommand{\Ell}{\mathcal E}
\newcommand{\Sym}{\mathcal S}
\newcommand{\sC}{\gamma}

\DeclareMathOperator{\rank}{rank}
\DeclareMathOperator{\tr}{tr}
\DeclareMathOperator{\conv}{conv}
\DeclareMathOperator{\Diag}{Diag}

\title{Most incompatible dichotomic qubit measurements:\\
four and six settings via the cut polytope and the elliptope}

\author{
Ion Nechita\thanks{Laboratoire de Physique Théorique, Université de Toulouse, CNRS, France.\\Email: \texttt{ion.nechita@univ-tlse3.fr}}
\and Monique Laurent\thanks{Centrum Wiskunde \& Informatica (CWI),
Amsterdam, and Tilburg University, The Netherlands.\\Email: \texttt{monique.laurent@cwi.nl}}}

\begin{document}
\maketitle

\begin{abstract}
We identify the most incompatible four and six dichotomic qubit measurements.  For four measurements the most incompatible quadruple consists of sharp
measurements whose Bloch axes are three coplanar lines at $60^\circ$ together
with the normal to their plane; we prove that it is unique up to unitary
equivalence, permutations and relabellings of outcomes.  For six
measurements, a most incompatible sextuple consists of sharp measurements
whose Bloch axes are the six edge directions of a regular tetrahedron.  Our approach casts the problem as
an optimization problem over Gram matrices of rank at most three, whose
constraints are formulated in terms of the cut polytope.  Optimality is certified by
explicit points of the cut polytope: for four measurements, a point built from
the linear dependence of the Bloch vectors and validated by the triangle
inequalities; for six measurements, a contraction of the elliptope into the
cut polytope by the factor $2/3$, derived from its hypermetric facets.
\end{abstract}

\tableofcontents

\section{Introduction}

Two quantum measurements are \emph{compatible}, or jointly measurable, if
they arise as the marginals of a single measurement.  The existence of
incompatible measurements, such as position and momentum, is a defining
feature of quantum theory \cite{Heisenberg1927,Bohr1928}, along with quantum entanglement and non-locality. Measurement incompatibility
is one of the resources behind Bell nonlocality \cite{Fine1982,wolf2009measurements}
and quantum steering \cite{quintino2014joint,uola2014joint,uola2015one}. We refer the reader to the excellent reviews
\cite{heinosaari2016invitation,guhne2021incompatible}.  A natural
way to quantify incompatibility is through robustness to noise.  Mixing every
effect of a $g$-tuple $E$ of dichotomic measurements with white noise,
$E_\pm\mapsto sE_\pm+(1-s)I/2$, makes the tuple compatible for $s$ small
enough; the largest such $s$ is the \emph{compatibility degree} $\sC(E)$
\cite{heinosaari2015noise,designolle2019incompatibility}, and its infimum
$\sC(d,g)$ over all $g$-tuples on $\C^d$ is the amount of noise that makes
\emph{every} such tuple compatible (Section~\ref{sec:reformulation}).  This
paper addresses the following question: \emph{what is the value of
$\sC(2,g)$, and which $g$-tuples of qubit measurements are most incompatible?} This question is of fundamental importance to quantum theory as the measurement counterpart of the characterization of maximal entanglement or maximal Bell inequality violations for other features of quantum mechanics. 

The first result in this direction is the bound $\sC(d,g)\geq1/\sqrt g$, with equality in large dimension $d$, which was
proved in \cite{bluhm2018joint}. The bound relies  on results from \cite{passer2018minimal},
recasting compatibility as the inclusion of the matrix diamond in a free
spectrahedron \cite{helton_matricial_2013,davidson2016dilations,bluhm2020compatibility}.
For qubits this bound is attained exactly when $g\leq3$, by sharp
measurements along orthogonal Bloch axes (see \cite{busch1986unsharp} and
Proposition~\ref{prop:easy}), corresponding to Pauli observables.  At the other end, $\sC(2,g)\geq1/2$ for every
$g$ \cite{bluhm2022steering}, and $1/2$ is precisely the noise level at which
all sharp qubit measurements become jointly measurable, by the local hidden
state model for two-qubit Werner states \cite{Wiseman2007} and the
correspondence between steering and joint measurability \cite{uola2015one}.
In between, no exact value was known: see-saw optimisation over sharp
measurements gives the numerical upper bounds $0.5547$, $0.5422$ and $0.5270$
for $g=4,5,6$ \cite[Table~I]{bavaresco2017most}.  For $g=4$, it was shown in
\cite{bluhm2025inclusion} that $\sC(2,4)\leq2/\sqrt{13}\approx0.5547$, and
equality was conjectured, supported by the Lasserre hierarchy; the
conjecture is also recorded in \cite[Eq.~(15)]{designolle2026most}, where
sum-of-squares hierarchies for most incompatible measurements are developed.
Our main results prove this conjecture and classify the most incompatible
quadruples.

\begin{maintheorem}\label{thm:A}
We have $\sC(2,4)=2/\sqrt{13}$.
A quadruple of dichotomic qubit measurements is
most incompatible if and only if it consists of sharp measurements whose Bloch
axes are three coplanar lines making angles of $60^\circ$ with each other and
the line perpendicular to their plane. 
\end{maintheorem}

We also settle the case of six measurements.

\begin{maintheorem}\label{thm:B}
We have $\sC(2,6)=\sqrt{10}/6$.  
The six sharp measurements whose Bloch axes are the
six edge directions of a regular tetrahedron, that is the lines spanned by
$(1,\pm1,0)$, $(1,0,\pm1)$ and $(0,1,\pm1)$, form a most incompatible
sextuple.
\end{maintheorem}

\begin{figure}[t]
\centering
\begin{minipage}{0.4\textwidth}\centering
\includegraphics[width=\textwidth]{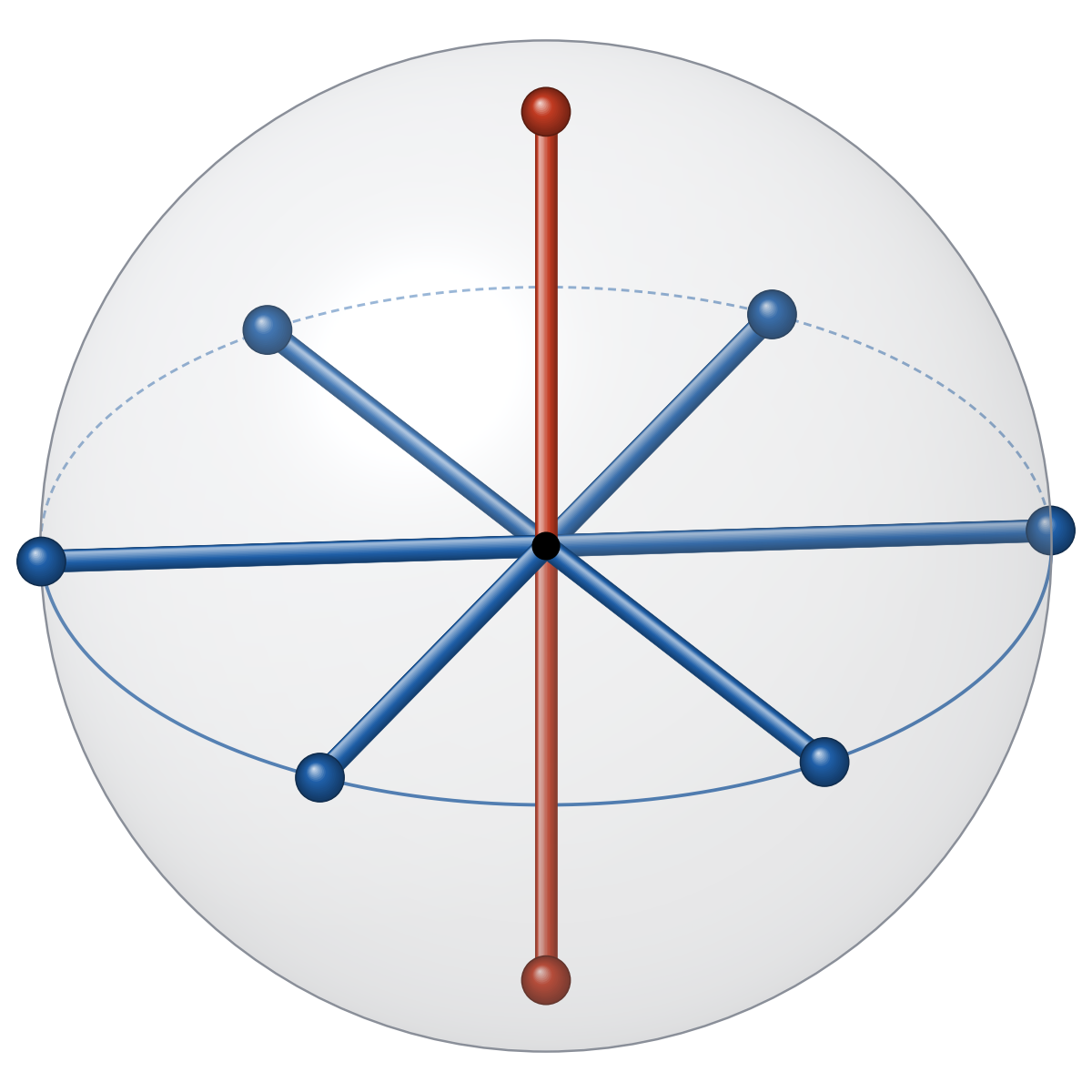}\\[0.3em]
{\small (a) $g=4$}
\end{minipage}\hspace{0.08\textwidth}%
\begin{minipage}{0.4\textwidth}\centering
\includegraphics[width=\textwidth]{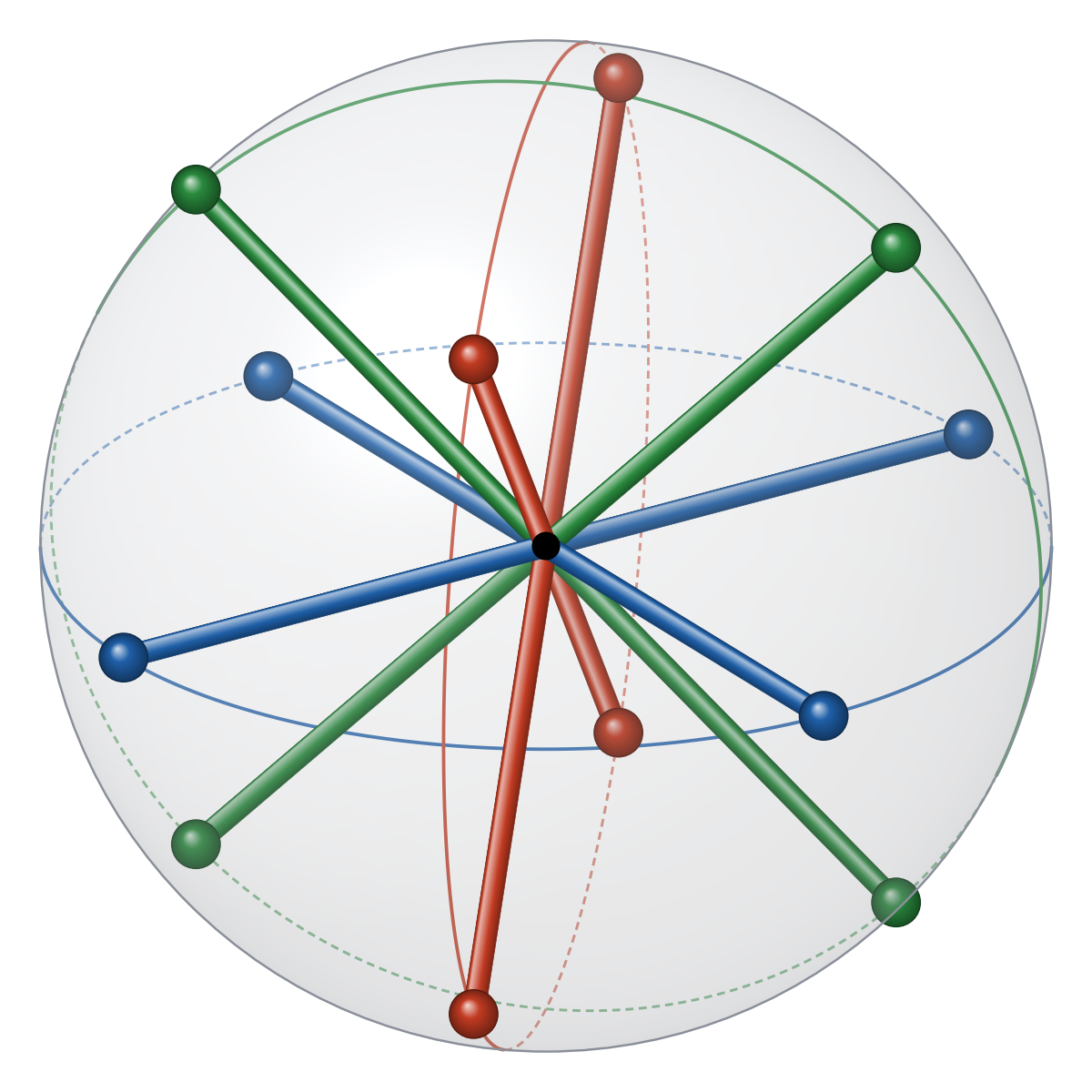}\\[0.3em]
{\small (b) $g=6$}
\end{minipage}
\caption[Most incompatible qubit measurements for g=4 and g=6]{Bloch
axes of the most incompatible sharp qubit measurements of
Theorem~\ref{thm:A} ($g=4$) and Theorem~\ref{thm:B} ($g=6$); each
measurement is drawn as the line through its two antipodal unit Bloch
vectors $\pm u_i$.  (a) Three coplanar axes making angles of $60^\circ$ with
each other (blue, on the blue great circle) and the axis perpendicular to
their plane (red).  (b) The six edge directions of a regular tetrahedron,
spanned by $(1,\pm1,0)$ (blue), $(1,0,\pm1)$ (red) and $(0,1,\pm1)$ (green);
the two axes of each colour are orthogonal and span the coordinate plane
drawn as the great circle of the same colour.}
\label{fig:g4-g6}
\end{figure}

The value $\sqrt{10}/6\approx0.5270$ matches the numerical bound of
\cite{bavaresco2017most}.  In contrast with Theorem~\ref{thm:A}, we do not
know whether the most incompatible sextuple is unique up to symmetries
(Remark~\ref{rem:six-unique}).  The most incompatible configurations of
Theorems~\ref{thm:A} and~\ref{thm:B} are displayed in
Figure~\ref{fig:g4-g6}.

\paragraph{Optimization reformulation using  the cut polytope.}
Our starting point is the reduction of \cite[Proposition~6.12]{bluhm2025inclusion}:
$1/\sC(2,g)$ is the largest value $R_g$ of $\sum_i\norm{x_i}$ taken over vectors
$x_1,\ldots,x_g\in\R^3$ whose $2^g$ signed sums $\sum_i\eps_ix_i$ lie in the
unit ball.  We give a short self-contained proof of this reduction in
Section~\ref{sec:reformulation}.  For the Gram matrix $G$ of the $x_i$, these constraints read
$\ip{\eps\eps^T}{G}\leq1$ for all $\eps\in\{\pm1\}^g$, that is, $\ip CG\leq1$
for every $C$ in the \emph{cut polytope}
$\CUT_g=\conv\{\eps\eps^T:\eps\in\{\pm1\}^g\}$.  Hence $R_g$ is the value of a
nonconvex
optimization problem over positive semidefinite matrices
of rank at most three; without the rank constraint, which reflects the
dimension of the Bloch ball, the problem is trivial
(Remark~\ref{rem:norank}).  Moment and sum-of-squares hierarchies
\cite{lasserre2001global,parrilo2003semidefinite,laurent2009sums} give
numerical bounds \cite{bluhm2025inclusion,designolle2026most}, but had not
produced exact values for $g\geq4$.

We obtain exact certificates from the polyhedral structure of the cut
polytope, a central object of combinatorial optimization
\cite{deza1997geometry}, and of its semidefinite relaxation, the
\emph{elliptope} $\Ell_g$ of correlation matrices
\cite{goemans1995improved,laurent1995positive}.  Every choice $C\in\CUT_g$ gives the
bound $\ip CG\leq\max_\eps\norm{\sum_i\eps_ix_i}^2$, and we choose $C$
adapted to the configuration $x$.  

For $g=4$, the rank constraint yields a
linear dependence $\sum_ic_ix_i=0$, from which we build $C$; its membership in
$\CUT_4$ is checked with the triangle inequalities, which describe $\CUT_4$
completely \cite{barahona1986cut}.  

For $g=6$, we take $C=\frac13I+\frac23U$,
where $U\in\Ell_6$ is the correlation matrix of the directions
$x_i/\norm{x_i}$, and membership in $\CUT_6$ follows from its hypermetric
facet description \cite{deza1997geometry}.  The largest factor by which the
elliptope can be contracted into the cut polytope is the inverse of the
Grothendieck constant of the complete graph
\cite{alon2006quadratic,laurent2011computing}; the qubit problem involves its
rank-three analogue, in the spirit of the rank-constrained Grothendieck
inequalities of \cite{briet2014grothendieck} and of the order-three
Grothendieck constant governing the nonlocality of two-qubit Werner states
\cite{acin2006grothendieck}.

\paragraph{Structure of the paper.}
Section~\ref{sec:reformulation} recalls the compatibility degree, the
reduction to the vector problem defining $R_g$ and its consequences for most
incompatible tuples, its Gram matrix formulation, and the case $g\leq3$.
Section~\ref{sec:cut} collects the facts on the cut polytope and the
elliptope that we need: hypermetric inequalities, the facets of $\CUT_4$ and
$\CUT_6$, and the contraction of the elliptope into the cut polytope.
Theorems~\ref{thm:A} and~\ref{thm:B} are proved in Sections~\ref{sec:four}
and~\ref{sec:six}, and Section~\ref{sec:conclusion} discusses open questions.

\section{The compatibility degree as an optimization problem}\label{sec:reformulation}

Throughout, $d\geq 1$ is the dimension of the quantum system and $I=I_d$ the
identity matrix.  A \emph{dichotomic measurement} on $\C^d$ is a pair
$E=(E_+,E_-)$ of \emph{positive semidefinite} matrices with $E_++E_-=I$.  Its
\emph{observable} is the Hermitian matrix $A:=E_+-E_-=2E_+-I$, which satisfies
$-I\preceq A\preceq I$; conversely every Hermitian $A$ with $-I\preceq A\preceq I$
is the observable of exactly one dichotomic measurement, $E_\pm=(I\pm A)/2$.

We introduce the notion of compatibility of dichotomic measurements; we refer the reader to the excellent review \cite{heinosaari2016invitation} for a more general discussion of compatibility of quantum measurements.

\begin{definition}
A $g$-tuple $E=(E^{(1)},\ldots,E^{(g)})$ of dichotomic measurements on $\C^d$
is \emph{compatible} if there is a measurement $(J_\eta)_{\eta\in\{\pm1\}^g}$
with $2^g$ outcomes, that is $J_\eta\succeq0$ and $\sum_\eta J_\eta=I$, whose
marginals are the given measurements:
\begin{equation}\label{eq:marginals}
 E^{(i)}_x=\sum_{\substack{\eta \in \{\pm 1\}^g \\ \eta_i=x}} J_\eta\qquad \forall i \in [g], \ \forall x = \pm 1.
\end{equation}
In terms of the observables 
$A=(A_1,\ldots,A_g)$ with $A_i=E^{(i)}_+-E^{(i)}_-$, condition
\eqref{eq:marginals} reads 
\begin{align}\label{eq:marginalA}
A_i=\sum_{\eta\in \{\pm 1\}^g}\eta_iJ_\eta \qquad \forall i \in [g],
\end{align}
in which case we also say that $A$ is {\em compatible}. Any $(J_\eta)_\eta$ satisfying \eqref{eq:marginals}, or equivalently \eqref{eq:marginalA}, is called a {\em joint measurement} for $E$ and $A$.
\end{definition}

The  reformulation  \eqref{eq:marginalA} is immediate: subtracting the two equations in
\eqref{eq:marginals} gives $A_i=\sum_\eta\eta_iJ_\eta$, and conversely, given
a measurement $(J_\eta)$ with $A_i=\sum_\eta\eta_iJ_\eta$, the sums
$\sum_{\eta_i=\pm1}J_\eta$ are positive semidefinite, add up to $I$, and have
difference $A_i$, so they equal $(I\pm A_i)/2=E^{(i)}_\pm$.

\medskip

The \emph{noisy version  with weight} $s\in[0,1]$ of a dichotomic measurement $E$ is defined as 
$E_\pm(s):=sE_\pm+(1-s)I/2$, whose  observable is simply $A(s)=sA$.  The definition extends in the obvious way to $g$-tuples of dichotomic measurements. Other physically relevant models of noisy measurement exist \cite{designolle2019incompatibility, loulidi2025physical}; in this paper we focus on the \emph{white noise model} described above which has the benefit of a very simple mathematical description in terms of simply scaling the corresponding observable.

The
set of compatible $g$-tuples of dichotomic measurements is convex and closed, being the image of the compact set of
measurements $(J_\eta)_\eta$ under the continuous marginal map
\eqref{eq:marginals}. It obviously contains the $g$-tuple $ (E^{(i)})_{i=1}^g$ with $E^{(i)}_{\pm}=I/2$
(with $J_\eta=2^{-g}I$ for all $\eta$ as joint measurement), and thus every $g$-tuple $E$ of dichotomic measurements becomes compatible at $s=0$. Hence, the 
maximum exists in the following program defining the parameter $\gamma(E)$.

\begin{definition}
The \emph{compatibility degree} of a $g$-tuple $E=(E^{(1)},\ldots,E^{(g)})$
of dichotomic measurements is
\begin{equation*}
 \sC(E):=\max\bigl\{s\in[0,1]:
 \bigl(E^{(1)}(s),\ldots,E^{(g)}(s)\bigr)\text{ is compatible}\bigr\}\,,
\end{equation*}
and the \emph{minimum compatibility degree} of $g$ dichotomic measurements
in dimension $d$ is
\begin{equation}\label{eq:def-sdg}
 \sC(d,g):=\inf\bigl\{\sC(E):
 E\text{ a $g$-tuple of dichotomic measurements on }\C^d\bigr\}\,.
\end{equation}
A $g$-tuple $E$ with $\sC(E)=\sC(d,g)$ is called \emph{most incompatible}.
The compatibility degree extends naturally to observables: if $A=(A_i)$ are the observables of the dichotomic measurements $E=(E^{(i)})$, we set $\gamma(A):=\gamma(E)$; equivalently, $\gamma(A)$ is the largest scalar $s\in [0,1]$ such that $sA$ is compatible.
\end{definition}

These are standard definitions in the theory of quantum measurements, specialized to the case of white noise; we refer the reader to, e.g.~\cite{uola2014joint, heinosaari2015noise,designolle2019incompatibility}, \cite[Section~III]{bluhm2018joint}, or \cite[Section~2.3]{bluhm2025inclusion}. Notation for these quantities varies in the literature: in the terminology of \cite{designolle2019incompatibility,designolle2026most}, $\sC(E)$ is the \emph{random incompatibility robustness} $\eta^{\mathrm r}_E$ of $E$ and $\sC(d,g)=\chi^{\mathrm r}_g(d;2)$, while in \cite{bluhm2025inclusion} $\sC(d,g)$ is denoted by $s_\C(d,g)$. The set of weights $s$ at which $E(s)$ is compatible is the whole
interval $[0,\sC(E)]$: for $0\le s'\leq s$ one has
$E_\pm(s')=\frac{s'}sE_\pm(s)+(1-\frac{s'}s)\frac I2$, and mixing a
compatible tuple with noise preserves compatibility (mix the joint
measurement $(J_\eta)$ with $I/2^g$ in the same proportion).  
In the  qubit case, $d=2$, we will see later in Corollary~\ref{cor:extremal-to-quantum} that
the infimum in \eqref{eq:def-sdg} is attained.

\medskip 

In this paper we consider the qubit case: $d=2$.
We shall make extensive use of the Bloch representation that provides a pleasant geometric picture. 

Every Hermitian
$2\times2$ matrix can be uniquely written as    
$X=a I+b\cdot\sigma$ with $a\in\R$,
$b\in\R^3$, where $b\cdot\sigma=b_1\sigma_1+b_2\sigma_2+b_3\sigma_3$ and
$\sigma_1,\sigma_2,\sigma_3$ are the Pauli matrices.  The eigenvalues of
$b\cdot\sigma$ are $\pm\norm b$, so that $-I\preceq a I+b\cdot\sigma\preceq I$
exactly when $|a|+\norm b\leq1$. 

For a unit vector $u\in\R^3$, the
\emph{sharp measurement with Bloch axis $u$} is the dichotomic measurement $E=(I\pm u\cdot\sigma)/2$ on $\C^2$,  whose observable is $A=u\cdot\sigma$; 
its two
effects are rank-one projections.  
Replacing $u$ by $-u$ exchanges the two
outcomes, so a sharp measurement is determined by the line $\R u$, its
\emph{axis}, and compatibility is unaffected by the choice of orientation. It is precisely this parametrization of qubit measurements that allows us to reduce the problem of finding most incompatible tuples to a vector optimization problem in $\R^3$, as we now explain.

\subsection{The vector optimization problem}

For $x=(x_1,\ldots,x_g)\in(\R^3)^g$ we use throughout the following quantities:
\begin{equation}\label{eq:LQM}
 L(x):=\sum_{i=1}^g\norm{x_i},\qquad
 Q(x):=\sum_{i=1}^g\norm{x_i}^2,\qquad
 M(x):=\max_{\eps\in\{\pm1\}^g}\Norm{\sum_{i=1}^g\eps_ix_i}\,,
\end{equation}
and we define the parameter
\begin{equation}\label{eq:def-Rg}
 R_g:=\max\bigl\{L(x):x\in(\R^3)^g,\ M(x)\leq1\bigr\}\,.
\end{equation}
The following reduction is the starting point of this paper.

\begin{proposition}[{\cite[Proposition~6.12]{bluhm2025inclusion}}]\label{prop:reformulation}
For every $g\geq 1$, $\sC(2,g)=1/R_g$.
\end{proposition}

We give a self-contained proof, based on three lemmas that also identify
the most incompatible tuples in Theorems~\ref{thm:A} and~\ref{thm:B}.

\begin{lemma}
\label{lem:witness}
Let $u_1,\ldots,u_g\in\R^3$ be unit vectors, let $E$ be the $g$-tuple of
sharp measurements with Bloch axes $u_1,\ldots,u_g$, and let
$x\in(\R^3)^g$ satisfy $M(x)\leq1$.  Then
\begin{equation}\label{eq:witness}
 \sC(E)\,\sum_{i=1}^g\ip{u_i}{x_i}\leq1\,.
\end{equation}
In particular, if $x\neq0$ and $x_i=\norm{x_i}u_i$ for every $i$, then
$\sC(E)\leq1/L(x)$.
\end{lemma}

\begin{proof}
Let $s=\sC(E)$, so that the observables $A_i(s)=s\,u_i\cdot\sigma$ are
compatible: $s\,u_i\cdot\sigma=\sum_\eta\eta_iJ_\eta$ for a measurement
$(J_\eta)_{\eta\in\{\pm1\}^g}$ on $\C^2$.  Set $Y_i:=-x_i\cdot\sigma$ and
$Y_\eta:=\sum_i\eta_iY_i=-(\sum_i\eta_ix_i)\cdot\sigma$.  
The eigenvalues of
$Y_\eta$ are $\pm\norm{\sum_i\eta_ix_i}$, so $M(x)\leq1$ gives
$Y_\eta\preceq I$ for every $\eta$.  Let $f_1,f_2$ be the standard basis of
$\C^2$ and let $\psi=(f_1\otimes f_2-f_2\otimes f_1)/\sqrt2\in\C^2\otimes\C^2$
be the singlet vector, which satisfies
$\ip{\psi}{(\sigma_a\otimes\sigma_b)\psi}=-\delta_{ab}$ for $a,b\in\{1,2,3\}$.
Hence, $\ip{\psi}{\bigl((u\cdot\sigma)\otimes(x\cdot\sigma)\bigr)\psi}=-\ip ux$
for all $u,x\in\R^3$.  Then we have
\begin{align*}
 s\sum_i\ip{u_i}{x_i}
 =\sum_i\Bigl\langle\psi,\bigl(A_i(s)\otimes Y_i\bigr)\psi\Bigr\rangle
 =\sum_\eta\Bigl\langle\psi,\bigl(J_\eta\otimes Y_\eta\bigr)\psi\Bigr\rangle
 \leq\sum_\eta\Bigl\langle\psi,\bigl(J_\eta\otimes I\bigr)\psi\Bigr\rangle
 =1.
\end{align*}
Here, the middle equality follows from
$\sum_iA_i(s)\otimes Y_i= \sum_i\sum_\eta \eta_iJ_\eta\otimes Y_i= \sum_\eta J_\eta\otimes (\sum_i\eta_i Y_i)=\sum_\eta J_\eta\otimes Y_\eta$, the inequality 
holds because $J_\eta\otimes(I-Y_\eta)\succeq0$ is a
tensor product of positive semidefinite matrices (since $J_\eta\preceq I$), and the last equality uses
$\sum_\eta J_\eta=I$ and $\norm\psi=1$.  This is precisely \eqref{eq:witness}.  If
$x_i=\norm{x_i}u_i$ then $\ip{u_i}{x_i}=\norm{x_i}$ and now
\eqref{eq:witness} reads $sL(x)\leq1$, finishing the proof.
\end{proof}

We
shall use two elementary operations which preserve the compatibility of a
tuple of observables $(A_1,\ldots,A_g)$.  The first one is \emph{convexity}: if
$(A_i)$ and $(A'_i)$ are compatible, then so is
$(\lambda A_i+(1-\lambda)A'_i)$ for every $\lambda\in[0,1]$
(take the convex combination of the two joint measurements of $A$ and $A'$).

The second property is \emph{classical post-processing}: if
the tuple of observables $(A_i)$ is compatible and $p_i,q_i\in\R$ satisfy $|p_i|+|q_i|\leq1$, then the tuple of observables
$(p_iA_i+q_iI)$ is compatible.  Indeed, if $(J_\eta)$ is a joint measurement
for $(A_i)$, then
\begin{equation*}
 J'_{\eta'}:=\sum_\eta\prod_{i=1}^g\frac{1+\eta'_i(p_i\eta_i+q_i)}2\,J_\eta,
 \qquad\eta'\in\{\pm1\}^g,
\end{equation*}
is a joint measurement for $(p_iA_i+q_iI)$: the coefficients are nonnegative
because $|p_i\eta_i+q_i|\leq1$, they sum to one over $\eta'$, and
$\sum_{\eta'}\eta'_iJ'_{\eta'}=\sum_\eta(p_i\eta_i+q_i)J_\eta=p_iA_i+q_iI$.

We will also use the following observation.
Let $u_1,\ldots,u_g\in\R^3$ be unit vectors and write
$u_i\cdot\sigma=P^{(i)}_+-P^{(i)}_-$, where $P^{(i)}_\pm=(I\pm u_i\cdot\sigma)/2$
are rank-one projections summing up to the identity.  For each $i$, the
$g$-tuple of observables with $u_i\cdot\sigma$ as $i$-th entry and remaining
zero entries is compatible, with joint measurement
$J^{(i)}_\eta=2^{1-g}P^{(i)}_{\eta_i}$: indeed, $\sum_\eta J^{(i)}_\eta=P^{(i)}_++P^{(i)}_-=I$,
$\sum_\eta\eta_iJ^{(i)}_\eta=P^{(i)}_+-P^{(i)}_-=u_i\cdot\sigma$, and
$\sum_\eta\eta_jJ^{(i)}_\eta=0$ for $j\neq i$.  By convexity, the average
$\frac1g\sum_{i=1}^gJ^{(i)}_\eta$ is a joint measurement for $\frac1gB$, where
$B=(u_i\cdot\sigma)_i$ is the $g$-tuple of sharp observables with Bloch axes
$u_1,\ldots,u_g$.  Hence $\frac1gB$ is compatible and $\gamma(B)\ge 1/g$.

\medskip
The second lemma shows that retaining only the sharp part of a tuple of
dichotomic measurements increases incompatibility.

\begin{lemma}\label{lem:sharpen}
Consider a $g$-tuple of dichotomic measurements on $\C^2$ with observables
$A_i=a_iI+b_i\cdot\sigma$ for some $a_i\in\R,b_i\in \R^3$, and let $B$ be a $g$-tuple of sharp observables
with Bloch axes $u_1,\ldots,u_g$, where the unit vectors $u_i$ satisfy
$b_i=\norm{b_i}u_i$.  Then, $B$ is at least as incompatible as $A$: $\sC(A)\geq\sC(B)$.  

Moreover, if $A_k$ is not sharp (i.e., $\|b_k\|<1$) and $\sC(B)<\sC(B_{\hat k})$, where
$B_{\hat k}$ is the $(g-1)$-tuple obtained by deleting the $k$-th entry
of $B$, then $\sC(A)>\sC(B)$.
\end{lemma}

\begin{proof}
Set $t_i:=\norm{b_i}$, so that $t_i+|a_i|\leq1$, and $r:=\sC(B)$.  
By the  observation above the lemma,  ${1\over g}B$ is compatible and thus $r=\gamma(B)\ge 1/g>0.$
For $s\in[0,r]$ the tuple
$(s\,u_i\cdot\sigma)_i$ is compatible and $sA_i=t_i(s\,u_i\cdot\sigma)+sa_iI$
with $t_i+s|a_i|\leq1$, and thus $(sA_i)_i$ is compatible by post-processing.  Hence,
$\sC(A)\geq r$, which shows the first claim.

Assume now that $t_k<1$ (the $k$-th measurement of $A$ is not sharp) and that
$r<r':=\sC(B_{\hat k})$; in particular $r<1$.  The $g$-tuple with observables
$r'u_i\cdot\sigma$ for $i\neq k$ and $0$ in position $k$ is compatible (append
a fair coin to a joint measurement of the $(g-1)$-tuple).  For
$\lambda\in(0,1]$, mixing it with the tuple of observables $(r\,u_i\cdot\sigma)_i$ shows that the
$g$-tuple with observables $\mu\,u_i\cdot\sigma$ for $i\neq k$ and
$\lambda r\,u_k\cdot\sigma$ in position $k$ is compatible, where
$\mu:=\lambda r+(1-\lambda)r'\leq1$.  Now, $\mu A_i=t_i(\mu\,u_i\cdot\sigma)+\mu
a_iI$ with $t_i+\mu|a_i|\leq1$ for $i\neq k$, and
$\mu A_k=\frac{\mu t_k}{\lambda r}(\lambda r\,u_k\cdot\sigma)+\mu a_kI$   with
\begin{equation*}
 \frac{\mu t_k}{\lambda r}+\mu|a_k|
 \leq\frac{\mu t_k}{\lambda r}+\mu(1-t_k)
={\lambda r+(1-\lambda)r'\over \lambda r}(t_k+\lambda r(1-t_k))
 =:\phi(\lambda)\,.
\end{equation*}
Since $\phi$ is continuous on $(0,1]$
and $\phi(1)=t_k+r(1-t_k)<1$, there is
$\lambda\in(0,1)$ with $\phi(\lambda)\le 1$. For this $\lambda$  the tuple
$(\mu A_i)_i$ is compatible by post-processing, and thus $\gamma(A)\ge \mu$. On the other hand, $\mu>r$ since $r'>r$ and $\lambda<1$.
Hence, $\sC(A)\geq\mu>r=\gamma(B)$, as desired.
\end{proof}

\begin{remark}
The first part of Lemma~\ref{lem:sharpen} is a form of monotonicity of the
compatibility degree under classical post-processing: the observable
$A_i=\norm{b_i}\,u_i\cdot\sigma+a_iI$ is a post-processing of the sharp observable
$u_i\cdot\sigma$.  Such monotonicity is not automatic: the compatibility degree
(the random incompatibility robustness $\eta^{\mathrm r}$) is not monotone under
general post-processings, which may change the number of outcomes
\cite[Counterexample~3]{designolle2019incompatibility}.  The proof above uses
that all measurements are dichotomic, the number of outcomes being kept fixed,
so that $sA_i=\norm{b_i}\,(s\,u_i\cdot\sigma)+sa_iI$, with $\norm{b_i}+s|a_i|\leq1$,
is itself a post-processing of the noisy observable $s\,u_i\cdot\sigma$.
\end{remark}

The third lemma shows that, for sharp measurements, the bound of
Lemma~\ref{lem:witness} is tight.

\begin{lemma}\label{lem:sharp-duality}
Let $B$ be the $g$-tuple of sharp
observables
with Bloch axes
$u_1,\ldots,u_g$.  Then
\begin{equation}\label{eq:sharp-duality}
 \frac1{\sC(B)}=\max\Bigl\{\sum_{i=1}^g\ip{u_i}{x_i}:
 x\in(\R^3)^g,\ M(x)\leq1\Bigr\}\,.
\end{equation}
\end{lemma}

\begin{proof}
By Lemma~\ref{lem:witness}, $\sum_i\ip{u_i}{x_i}\leq1/\sC(B)$ whenever
$M(x)\leq1$, so it suffices to exhibit such an $x$ with equality.  The parameter
$\sC(B)$ is the optimal value of the semidefinite program
(cf.~\cite[Appendix~E]{designolle2019incompatibility}, where the analogous
formulation is written in terms of effects)
\begin{equation*}
 \max\Bigl\{s\;:\;J_\eta\succeq0\ (\eta\in\{\pm1\}^g),\
 \sum_\eta J_\eta=I,\
 \sum_\eta\eta_iJ_\eta=s\,u_i\cdot\sigma\ (i\in[g])\Bigr\},
\end{equation*}
whose dual is
\begin{equation*}
 \min\Bigl\{\tr Z\;:\;Z\succeq\sum_i\eta_iY_i\ (\eta\in\{\pm1\}^g),\
 \sum_i\tr\bigl((u_i\cdot\sigma)Y_i\bigr)=1\Bigr\},
\end{equation*}
in the variables $s\in\R$ and $J_\eta,Z,Y_i$ Hermitian of size two.  The
primal program is strictly feasible ($s=0$, $J_\eta=2^{-g}I$) and bounded
($s\leq1$, since $s\,u_1\cdot\sigma=\sum_\eta\eta_1J_\eta\preceq\sum_\eta
J_\eta=I$). Hence, by strong duality for semidefinite programs (see,
e.g.,~\cite{wolkowicz2012handbook} or \cite[Section~III.A]{designolle2019incompatibility}), the dual has an optimal solution
$(Z,Y_1,\ldots,Y_g)$ with $\tr Z=\sC(B)$.  Write $Z=\zeta I+z\cdot\sigma$ and
$Y_i=\alpha_iI+y_i\cdot\sigma$ with $\zeta,\alpha_i\in\R$ and $z,y_i\in\R^3$.
Since $\tr\bigl((u\cdot\sigma)(v\cdot\sigma)\bigr)=2\ip uv$, we get
$2\zeta=\sC(B)$ and $2\sum_i\ip{u_i}{y_i}=1$. Hence, $\zeta=\gamma(B)/2 \ge 1/(2g)>0$ (since $\gamma(B)\ge 1/g$, as observed earlier). 

Fix $\eta$ and set
$a:=\sum_i\eta_i\alpha_i$, $w:=\sum_i\eta_iy_i$.  As the eigenvalues of
$\alpha I+v\cdot\sigma$ are $\alpha\pm\norm v$, the dual constraints for
$\eta$ and $-\eta$ read $\zeta-a\geq\norm{z-w}$ and $\zeta+a\geq\norm{z+w}$;
adding them gives $2\zeta\geq\norm{z-w}+\norm{z+w}\geq2\norm w$.  As $\eta$
is arbitrary, this gives $M(y)\leq\zeta$,   
and thus $x:=y/\zeta$ satisfies $M(x)\leq1$. Moreover, using  $2\sum_i\ip{u_i}{y_i}=1$ and $2\zeta=\sC(B)$, we obtain
$\sum_i\ip{u_i}{x_i}=\sum_i \ip{u_i}{y_i}/\zeta= 1/(2\zeta)=1/\sC(B)$.
\end{proof}

\begin{proof}[Proof of Proposition~\ref{prop:reformulation}]
Let $x\in(\R^3)^g$ with $x\neq0$ and $M(x)\leq1$, and let $u_i:=x_i/\norm{x_i}$
if $x_i\neq0$ and $u_i$ be an arbitrary unit vector if $x_i=0$.  By
Lemma~\ref{lem:witness}, the sharp measurements with Bloch axes
$u_1,\ldots,u_g$ have compatibility degree at most $1/L(x)$, so
$\sC(2,g)\leq1/L(x)$. Taking the supremum over $x$ gives
$\sC(2,g)\leq1/R_g$.

Conversely,
consider a $g$-tuple of dichotomic measurements on $\C^2$ with
observables $A_i=a_iI+b_i\cdot\sigma$, and let $B$ be the $g$-tuple of sharp observables
with Bloch axes $u_i$, where the unit vectors $u_i$ satisfy
$b_i=\norm{b_i}u_i$.  Lemma~\ref{lem:sharpen} gives $\sC(A)\geq\sC(B)$.
Lemma~\ref{lem:sharp-duality}, together with $\ip{u_i}{x_i}\leq\norm{x_i}$,
gives $1/\sC(B)\leq\max\{L(x):M(x)\leq1\}=R_g$.  Hence $\sC(A)\geq1/R_g$ for
every $A$, that is, $\sC(2,g)\geq1/R_g$.
\end{proof}

Lemma~\ref{lem:witness} and Proposition~\ref{prop:reformulation}
allow us to translate the vector problem \eqref{eq:def-Rg} into a statement about most incompatible tuples of qubit measurements.

\begin{corollary}\label{cor:extremal-to-quantum}
Let $x\in(\R^3)^g$ attain the maximum in \eqref{eq:def-Rg}, and for each
$i$ let $u_i=x_i/\norm{x_i}$ if $x_i\neq0$ and let $u_i$ be an arbitrary
unit vector if $x_i=0$.  Then the $g$-tuple $E$ of sharp measurements with Bloch axes
$u_1,\ldots,u_g$ is most incompatible:
$\sC(E)=\sC(2,g)=1/R_g$.
\end{corollary}

\begin{proof}
Since $x_i=\norm{x_i}u_i$ for every $i$ and $L(x)=R_g>0$,
Lemma~\ref{lem:witness} gives $\sC(E)\leq1/L(x)=1/R_g$, and
Proposition~\ref{prop:reformulation} gives $1/R_g=\sC(2,g)\leq\sC(E)$.
\end{proof}

Corollary~\ref{cor:extremal-to-quantum} produces most incompatible tuples
from maximizers of \eqref{eq:def-Rg}.  The converse statement, that every most
incompatible quadruple arises in this way, is proved in Theorem~\ref{thm:A} for the case of $g=4$ measurements, 
using Lemmas~\ref{lem:sharpen} and~\ref{lem:sharp-duality}.

From now on we study the vector optimization problem (\ref{eq:def-Rg}) defining the parameter $R_g$.  We gather below some elementary properties of the quantities $L$, $Q$, $M$ (from \eqref{eq:LQM}) and $R_g$.

\begin{lemma}\label{lem:basic}
Let $x\in(\R^3)^g$.
\begin{enumerate}[label=\textup{(\alph*)}]
\item $\norm{x_i}\leq M(x)$ for every $i$; in particular $M(x)=0$ only for
$x=0$.
\item The maximum in \eqref{eq:def-Rg} is attained, and
$R_g=\max\{L(x)/M(x):x\neq0\}$.
\item $L(x)$ and $M(x)$ are unchanged when all $x_i$ are transformed by one
orthogonal map of $\R^3$, when the indices are permuted, and when some of the
$x_i$ are replaced by $-x_i$.
\end{enumerate}
\end{lemma}

\begin{proof}
(a) If $\eps$ and $\eps'$ differ exactly in the $i$-th sign, then
$\sum_j\eps_jx_j-\sum_j\eps'_jx_j=\pm2x_i$, so $2\norm{x_i}\leq2M(x)$.

(b) The feasible set $\{x: M(x)\leq1\}$ is closed, since $M(x)$ is continuous, and
bounded by (a), so the continuous function $L(x)$ attains its maximum on it.
For the second formula, $M(x)>0$ for $x\neq0$ by (a), and $L(x)$ and $M(x)$ are
positively homogeneous of degree one: $x/M(x)$ is feasible with
$L(x/M(x))=L(x)/M(x)$, so $L(x)/M(x)\leq R_g$, while a maximiser $x^\star$
has $L(x^\star)/M(x^\star)\geq L(x^\star)=R_g$.

(c) The set of signed sums $\{\sum_i\eps_ix_i: \epsilon\in\{\pm 1\}^g\}$ is invariant under the three
operations, and so is the (multi)set of lengths.
\end{proof}

\subsection{Gram matrices and the rank constraint}

It turns out that one can further reformulate the vector problem \eqref{eq:def-Rg} as a matrix problem with a rank constraint.
Let $\Sym^g$ be the space of real symmetric $g\times g$ matrices with the
inner product $\ip AB=\tr(AB)$. A matrix $X\in \Sym^g$ is positive semidefinite, denoted $X\succeq 0$, if all its eigenvalues are nonnegative.  The Gram matrix of a $g$-tuple of vectors $x=(x_i)\in(\R^3)^g$ is defined as 
$G(x):=(\ip{x_i}{x_j})_{i,j=1}^g\in\Sym^g$.  Its diagonal entries are
$\norm{x_i}^2$ and, for every $\eps\in\{\pm1\}^g$,
\begin{equation}\label{eq:signed-sum-quadratic}
 \Norm{\sum_i\eps_ix_i}^2=\sum_{i,j}\eps_i\eps_j\ip{x_i}{x_j}
 =\langle \eps, G(x)\eps\rangle=\langle \epsilon\epsilon^T,G(x)\rangle.
\end{equation}
We will use below the (easy to verify) fact that $\sum_{\eps\in\{\pm 1\}^g}\eps\eps^T= 2^g I.$

We can now restate our main optimization problem in terms of Gram matrices that have rank at most three, i.e., as a semidefinite program with a rank constraint; see also \cite[Section~6]{bluhm2025inclusion}.

\begin{proposition}\label{prop:gram}
For every $g\geq 1$,
\begin{equation}\label{eq:gram-formulation}
 R_g=\max\Bigl\{\sum_{i=1}^g\sqrt{G_{ii}}\;:\;
 G\in\Sym^g,\ G\succeq0,\ \rank G\leq3,\
 \langle \eps, G\eps\rangle\leq1\text{ for all }\eps\in\{\pm1\}^g\Bigr\}\,.
\end{equation}
\end{proposition}

\begin{proof}
A matrix $G\in\Sym^g$ is positive semidefinite of rank at most three if and
only if it is the Gram matrix of some $x\in(\R^3)^g$: if $G=G(x)$ this is
clear, and conversely a spectral decomposition writes $G=VV^T$ with
$V\in\R^{g\times3}$, and the rows of $V$ are the required vectors.  Under
this correspondence, $\sum_i\sqrt{G_{ii}}=L(x)$ and, by
\eqref{eq:signed-sum-quadratic}, the constraints $\langle \eps, G\eps\rangle\leq 1$ say
$M(x)\leq1$.
\end{proof}

\begin{remark}\label{rem:norank}
Dropping the constraint $\rank G\leq3$ in \eqref{eq:gram-formulation} renders the problem trivial. 
Indeed, any feasible $G$ satisfies $\tr(G)={1\over 2^g}\sum_{\eps\in\{\pm 1\}^g}\langle \eps\eps^T,G\rangle \le 1$
and then
$\sum_i\sqrt{G_{ii}}\leq\sqrt{g}\sqrt{\tr G}\leq\sqrt g$ by the Cauchy--Schwarz
inequality.  On the other hand, the matrix $G=I_g/g$ is feasible with value $\sqrt g$.  So the
relaxed problem (with no rank constraint) has optimal value $\sqrt g$ for every $g$, whereas, as we now show,
$R_g<\sqrt g$ as soon as $g\geq4$.
\end{remark}

\medskip We state now the first non-trivial result about the
optimization problem \eqref{eq:def-Rg} (or (\ref{eq:gram-formulation})), showing that the problem is easy when $g\leq3$, in which case the rank constraint is not active.

\begin{proposition}\label{prop:easy}
For every $g\geq 1$ one has $R_g\leq\sqrt g$, with equality if and only if
$g\leq3$.  For $g\leq3$ the maximum is attained at $x_i=e_i/\sqrt g$, where
$e_1,e_2,e_3$ is an orthonormal basis of $\R^3$.
\end{proposition}

\begin{proof}
As observed in Remark \ref{rem:norank}, any feasible $G$ satisfies $\tr(G)\le 1$ and thus $$\sum_i\sqrt{G_{ii}}\le \sqrt g\sqrt{\tr(G)}\le \sqrt g,$$ using Cauchy-Schwartz inequality for the first inequality. 
Hence, $R_g\le \sqrt g$ holds. If $g\le 3$, then $G=I/g$ 
provides a feasible solution with value $\sqrt g$ and thus $R_g=\sqrt g$. This optimal solution is the Gram matrix of vectors $x_i=e_i/\sqrt g$, where $e_1,\ldots,e_g$ is an orthonormal basis of $\R^g$.

Assume equality $R_g=\sqrt g$ holds, we show that $g\le 3$. Let $G$ be a feasible solution with value $\sum_i\sqrt{G_{ii}}=\sqrt g$. Then, $\tr(G)=1$ and equality in Cauchy-Schwartz inequality implies that all $G_{ii}$ are equal, and thus $G_{ii}=1/g$ for $i\in [g]$.
Then, $\eps^T G\eps\le 1$ is equivalent to $\sum_{i<j}\eps_i\eps_j G_{ij}\le 0$.
We show that $G_{12}=0$. For this consider $\eps=(1,1,1,\cdots,1)$ and $\eps'=(1,1,-1,\ldots,-1)$. Adding up $\eps^T G \eps\le 1$ and $(\eps')^TG\eps'\le 1$ gives $ G_{12}+\sum_{3\le i<j\le g}G_{ij}\le 0$.
Doing the same with $\eps=(1,-1,1,\ldots,1)$ and $\eps'=(1,-1,-1,\ldots,-1)$ gives the inequality
$ -G_{12}+\sum_{3\le i<j\le g} G_{ij}\le 0$. Combining both gives $\sum_{3\le i<j\le g}G_{ij}\le 0$. On the other hand,  
$\sum_{3\le i<j\le g}G_{ij}\ge 0$ since $G\succeq 0$. 
Hence, $\sum_{3\le i<j\le g}G_{ij}=0$, which gives
$G_{12}=0$, and the same applies to the other off-diagonal entries. So, $G=I/g$ holds. Since $G$ has rank at most 3, we must have $g\le 3$.
\end{proof}

As the above result shows, equality $R_g=\sqrt g$ is thus impossible for $g\geq4$, and the bound $\sqrt g$ is no longer
the answer.  The above proof used one specific probability distribution on the
signs, the uniform one (corresponding to the matrix $I={1\over 2^g}\sum_\eps \eps\eps^T$). In the remainder of the paper we will replace it by
distributions adapted to the configuration, and the natural home for such
distributions is the cut polytope and its semidefinite relaxation by the elliptope.

\section{The cut polytope and the elliptope}\label{sec:cut}

For an integer $g\ge 1$, the cut polytope $\CUT_g$ is defined as the convex hull of the matrices $\eps\eps^T$ for $\eps\in\{\pm 1\}^g$. The elliptope $\mathcal E_g$ is defined as the set of positive semidefinite matrices with an all-ones diagonal,
$$\mathcal E_g=\{G\in \Sym^g: G\succeq 0, G_{ii}=1 \text{ for all } i\in [g]\}.$$
Given an integer $r\ge 1$, we also consider the rank constrained elliptope
$$\mathcal E^{(r)}_g=\{G\in \mathcal E_g: \rank(G)\le r\}.$$
So, we have $\CUT_g=\mathcal E^{(1)}_g\subseteq \mathcal E^{(r)}_g\subseteq \mathcal E^{(r+1)}_g\subseteq \mathcal E_g$.

\begin{lemma}\label{lem:support}
Let $x\in(\R^3)^g$ with Gram matrix $G=G(x)$.  Then we have
\begin{equation}\label{eq:support}
 M(x)^2=\max_{C\in\CUT_g}\ip CG\,.
\end{equation}
More precisely, if $C=\sum_\eps p_\eps \eps\eps^T 
\in \CUT_g$ with $p$ a probability
distribution on $\{\pm1\}^g$,
then
\begin{equation}\label{eq:one-point}
 \ip CG=\sum_{\eps}p_\eps\Norm{\sum_i\eps_ix_i}^2\leq M(x)^2\,,
\end{equation}
with equality if and only if $p_\eps=0$ for every $\eps$ outside the set
$\{\eps\in\{\pm1\}^g:\norm{\sum_i\eps_ix_i}=M(x)\}$.
\end{lemma}

\begin{proof}
This follows directly from the definitions.
\end{proof}

Combining Lemma~\ref{lem:support} with Proposition~\ref{prop:gram} describes
$R_g$ as a maximum over the rank-three part of the polar body of the cut
polytope: 
$R_g$ is the largest value of $\sum_i\sqrt{G_{ii}}$ over the
positive semidefinite matrices $G$ of rank at most three with $\ip CG\leq1$
for all $C\in\CUT_g$.  We shall not use this formulation directly.  Instead, we use the bound \eqref{eq:one-point}: a single well chosen
$C\in\CUT_g$ gives a lower bound on $M(x)^2$, and the proof of
Proposition~\ref{prop:easy} is the case $C=I_g$.

\subsection{Hypermetric inequalities for the cut polytope}

To decide whether a given matrix belongs to $\CUT_g$ one needs separating
inequalities, and ultimately a facet description of $\CUT_g$.  Such an explicit description is known  for small values $g\le 7$, see \cite[Chapter~30.6]{deza1997geometry}. Nevertheless many classes of (facet defining) inequalities of $\CUT_g$ are known for any $g$, 
see \cite[Chapter~28]{deza1997geometry} for detailed background and references. 

For an integer vector $b\in\Z^g$, its {\em gap} is the parameter $\text{gap}(b)=\min_{\epsilon\in\{\pm 1\}^g}|\eps ^T b|$. Since $\eps_ib_i-b_i\in\{0,-2b_i\}$ is even, $\eps^Tb\equiv\sum_ib_i\pmod 2$ for every $\eps$; hence $\text{gap}(b)\ge 1$ if $\sum_ib_i$ is odd. Then the inequality $\langle b, Cb\rangle \ge \text{gap}(b)^2$ is valid for $\CUT_g$. We will only use the  hypermetric inequalities, obtained when $\text{gap}(b)=1$.

\begin{lemma}\label{lem:hypermetric}
Let $b\in\Z^g$ be an integer vector with $\text{gap}(b)=1$.  Then, 
$\langle b, Cb \rangle \geq 1$ for every $C\in\CUT_g$.
\end{lemma}

\begin{proof}
For a vertex  $C=\eps\eps^T$
of $\CUT_g$ one has $\langle b, Cb \rangle=\langle \eps, b \rangle^2\ge 1$.
The function $C\mapsto \langle b, Cb \rangle$ is linear,
so the inequality persists on the convex hull.
\end{proof}

The case $b=\eta_ie_i+\eta_je_j+\eta_ke_k$ with distinct $i,j,k$ and signs
$\eta_i,\eta_j,\eta_k\in\{\pm 1\}$ gives $\langle b, Cb \rangle=3+2(\eta_i\eta_jC_{ij}+\eta_i\eta_kC_{ik}
+\eta_j\eta_kC_{jk})\geq 1$, known as  the \emph{triangle inequalities}
\begin{equation}\label{eq:triangle}
 1+\eta_i\eta_jC_{ij}+\eta_i\eta_kC_{ik}+\eta_j\eta_kC_{jk}\geq0\,.
\end{equation}
Negating all three signs gives the same inequality, so each triple
$\{i,j,k\}$ carries four triangle inequalities.

\begin{example}\label{ex:strict}
  One can use the triangle inequalities to show that the elliptope is strictly larger than the cut polytope for $g\geq3$. Indeed, let $u_1,u_2,u_3\in\R^2$ be unit vectors with $u_1+u_2=u_3$, and pad the list with arbitrary unit vectors
$u_4,\ldots,u_g\in\R^2$. Let $X$ be their Gram matrix, which is an element of
$\Ell_g^{(2)} \subseteq \Ell_g$.  For $b=(1,1,-1,0,\ldots,0)$ one has
$\langle b, Xb \rangle=\norm{u_1+u_2-u_3}^2=0<1$, so $X\notin\CUT_g$ by
Lemma~\ref{lem:hypermetric}.  Hence $X \in \Ell_g\setminus\CUT_g$ for every $g\geq 3$.

On the other hand, for $g\leq2$, one has
$\CUT_g=\Ell_g$. Actually, for $g=2$ both sets are the segment $X_{12}\in[-1,1]$.
\end{example}

For $g=3$ and $g=4$ the triangle inequalities describe the cut polytope
completely, and for $g=6$ the facets are known to arise from hypermetric inequalities.  We recall next these two facts.

\begin{theorem}\label{thm:facets}
We have the following facet descriptions of the cut polytopes $\CUT_4$ and $\CUT_6$:
\begin{enumerate}[label=\textup{(\alph*)}]
\item \textup{(\cite[Corollary~3.10]{barahona1986cut}, \cite[Chapter~27]{deza1997geometry})}
A matrix $C\in\Sym^4$ with an all-ones diagonal lies in $\CUT_4$ if and only if it
satisfies the $16$ triangle inequalities \eqref{eq:triangle}.
\item \textup{(\cite[Section~30.6]{deza1997geometry})}
A matrix $C\in\Sym^6$ with an all-ones diagonal lies in $\CUT_6$ if and only if
$\langle b, Cb  \rangle\geq 1$ for every vector $b$ obtained from one of
\begin{equation}\label{eq:six-facet-reps}
 (1,1,-1,0,0,0),\qquad(1,1,1,-1,-1,0),\qquad(2,1,1,-1,-1,-1)
\end{equation}
by permuting the coordinates and changing the signs of some of them.  Up to
the common sign of $b$, these are $80$, $96$ and $192$ inequalities, thus $368$ in
total, and each of them defines a facet of $\CUT_6$.
\end{enumerate}
\end{theorem}

\subsection{Contracting the elliptope into the cut polytope}

The Gram matrix of unit vectors in $\R^3$ is an element of
the rank-constrained elliptope $\Ell_g^{(3)}$, which in general is not in $\CUT_g$
(see Example~\ref{ex:strict}).  Contracting it towards the identity, which is the
center of both bodies, eventually brings it inside the cut polytope.

\begin{definition}
For $g\geq1$ and $r\geq1$ let us define the following \emph{contraction radii}:
\begin{align}
 \rho_g&:=\max\bigl\{\rho\in[0,1]:
 (1-\rho)I_g+\rho X\in\CUT_g\text{ for every }X\in\Ell_g\bigr\}\,,
 \label{eq:def-rho}\\
 \rho_g^{(r)}&:=\max\bigl\{\rho\in[0,1]:
 (1-\rho)I_g+\rho X\in\CUT_g\text{ for every }X\in\Ell_g^{(r)}\bigr\}\,.
 \nonumber
\end{align}
\end{definition}

We have the following basic properties of the contraction radii whose (easy) proofs are left to the reader.

\begin{lemma}
Fix $g$ and $r$.  We have:
\begin{equation}\label{eq:rho-monotone}
 1=\rho_g^{(1)}\geq\rho_g^{(2)}\geq\cdots\geq\rho_g^{(g)}=\rho_g,
 \qquad
 \rho_{g+1}^{(r)}\leq\rho_g^{(r)}\,.
\end{equation}
\end{lemma}

We can now state the first non-trivial bound on the contraction radii, which will be important later for the qubit problem.

\begin{proposition}\label{prop:barrier}
For every $g\geq3$, 
$$\rho_g\leq\rho_g^{(3)}\leq\rho_g^{(2)}\leq \frac 2 3.$$
\end{proposition}

\begin{proof}
Let $X\in\Ell_g^{(2)}$ be the Gram matrix of Example~\ref{ex:strict}, built
from unit vectors satisfying $u_1+u_2=u_3$, and let $b=(1,1,-1,0,\ldots,0)$. Then, we have
$\langle b, Xb \rangle=0$ and $\|b\|^2=3$.  If $\rho$ is feasible  for the parameter $\rho^{(2)}_g$ in \eqref{eq:def-rho}, then 
Lemma~\ref{lem:hypermetric} applied to the contracted matrix
gives
\begin{equation*}
 1\leq \langle b, \bigl((1-\rho)I_g+\rho X\bigr)b \rangle =3(1-\rho)+\rho\langle b, Xb \rangle=3(1-\rho),
\end{equation*}
and thus $\rho\leq2/3$.  This shows $\rho^{(2)}_g\le 2/3$ and the  other inequalities follow using \eqref{eq:rho-monotone}.
\end{proof}

In Lemma \ref{lem:cut6}
we will show that $\rho_6=2/3$, so that the bound of
Proposition~\ref{prop:barrier} is attained for $3\leq g\leq6$.

\begin{remark}
Let $\pi$ be the projection of $\Sym^g$ onto the subspace $\R^{g\choose 2}$ indexed by the off-diagonal entries.
Since $\pi$ eliminates the term $(1-\rho)I_g$ and every matrix in $\CUT_g$ or
$\Ell_g$ has an all-ones diagonal, a factor $\rho$ is feasible  in
\eqref{eq:def-rho} if and only if $\rho\,\pi(\Ell_g)\subseteq\pi(\CUT_g)$.
Thus, equality  $\rho_g=1/\kappa(\mathsf K_g)$ holds, where
$\kappa(\mathsf K_g)=\min\{\mu:\pi(\Ell_g)\subseteq\mu\,\pi(\CUT_g)\}$ is the \emph{Grothendieck constant} of the complete graph $\mathsf K_g$ in the sense of Alon et al. \cite{alon2006quadratic} (see also Laurent and Varvitsiotis
\cite{laurent2011computing}).
It is shown in \cite{alon2006quadratic} that the Grothendieck constant $\kappa(\mathsf K_g)$ grows like $\log g$, so
$\rho_g=\Theta(1/\log g)$ in the asymptotic regime and $\rho_g\rightarrow 0$ as $g\rightarrow \infty$. In this paper we are interested in the rank-three radius
$\rho_g^{(3)}$, with the additional rank 3 constraint, and as we shall see, this parameter may behave differently.
\end{remark}

\section{Four settings}
\label{sec:four}

In this section we prove the first result of this paper, Theorem~\ref{thm:A}. Using Proposition~\ref{prop:reformulation}, our goal is to show that $R_4=\sqrt{13}/2$. By combining with Lemma \ref{lem:basic}(b), we have 
\begin{align*}
R_4=\max_{x\in (\R^3)^4} \{L(x): M(x)\le 1\}=\max_{x\in (\R^3)^4, x\ne 0}{L(x)\over M(x)}.
    \end{align*}
Throughout
this section we shall use the following notation (following \eqref{eq:LQM}): for a vector $x=(x_1,\ldots,x_4)\in(\R^3)^4$, we denote   
$$\ell_i:=\norm{x_i}, \qquad G(x):=(\ip{x_i}{x_j})_{i,j=1}^4, \qquad L(x):=\sum_{i=1}^4 \norm{x_i}, \quad \text{ and } \quad M(x):=\max_{\eps\in\{\pm1\}^4}\Norm{\sum_{i=1}^4\eps_ix_i},$$
also setting $G=G(x)$, $L=L(x)$ and $M=M(x)$ for compact notation.

The proof technique is similar to the one of Proposition~\ref{prop:easy}:   we will bound $M(x)^2$
from below by $\ip CG$ for a well selected matrix $C\in\CUT_4$ (recall Lemma~\ref{lem:support}) and 
conclude with the Cauchy--Schwarz inequality.  Since now we are considering the $g=4$ case, by Remark~\ref{rem:norank}, the
rank constraint must enter the argument.  For four vectors in $\R^3$ it says
that there is a linear dependence $\sum_{i=1}^4c_ix_i=0$ with $c\neq0$ or,
equivalently, $Gc=0$, and we will build the matrix  $C$  from this vector $c$.  

In the next lemma we indicate a construction for matrices $C\in \CUT_4$ from vectors $c\in\R^4$. The reasons for this particular choice are explained in Remark~\ref{rem:four-Cc} right after the lemma.

\begin{lemma}\label{lem:cut-four}
Let $c\in\R^4$ with $c_1\geq c_2\geq c_3\geq c_4\geq0$ and $c_2>0$, and let
$P_c:=c_1c_2+c_1c_3+c_2c_3$.  Then, $P_c>0$ and the matrix
\begin{equation}\label{eq:Cc}
 C_c:=I_4+\frac1{P_c}\bigl(\Diag(c_1^2,\ldots,c_4^2)-cc^T\bigr),
\end{equation}
or, in coordinates,
\begin{equation}\label{eq:Cc-coordinates}
  (C_c)_{ij}=\begin{cases} 1 & \text{if } i=j,\\[2mm]
  -\displaystyle{\frac{c_ic_j}{P_c}} & \text{if } i\neq j,
\end{cases}   
\end{equation}
is an element of $\CUT_4$.
\end{lemma}

\begin{proof}
Since all terms are nonnegative and $c_1\geq c_2>0$, we have
$P_c\geq c_1c_2\geq c_2^2>0$.
For distinct $i,j,k\in[4]$ write $e_{ijk}:=c_ic_j+c_ic_k+c_jc_k$.  As
$c_1\geq c_2\geq c_3\geq c_4\geq0$, the largest of these four sums is
$e_{123}=P_c$.  Since $C_c$ has an all-ones
diagonal, by Theorem~\ref{thm:facets}(a) it suffices to check the triangle
inequalities \eqref{eq:triangle}.  For distinct $i,j,k$ and signs
$\eta_i,\eta_j,\eta_k$, using $c\geq0$,
\begin{equation*}
 1+\eta_i\eta_j(C_c)_{ij}+\eta_i\eta_k(C_c)_{ik}+\eta_j\eta_k(C_c)_{jk}
 =1-\frac{\eta_i\eta_jc_ic_j+\eta_i\eta_kc_ic_k+\eta_j\eta_kc_jc_k}{P_c}
 \geq1-\frac{e_{ijk}}{P_c}\geq0\,.\qedhere
\end{equation*}
\end{proof}

\begin{remark}\label{rem:four-Cc}
The matrix $C_c$ above can be understood as the outcome of a line search in $\CUT_4$. The proof of
Theorem~\ref{thm:four} below needs a matrix $C\in\CUT_4$ for which the lower bound
$\ip CG\leq M^2$ of Lemma~\ref{lem:support} can be evaluated knowing only the
lengths $\ell_i$ and a kernel vector $c$ of $G$ (recall that $G$ is rank deficient, since it is the Gram matrix of a set of four vectors in $\R^3$). The trivial choice is the
barycenter $I_4$ of $\CUT_4$, used in the proof of Proposition~\ref{prop:easy}: it
gives $\ip{I_4}G=\sum_i\ell_i^2$ and ignores $c$. Since $\ip{cc^T}G=\ip c{Gc}=0$,
moving from $I_4$ in the direction $\Diag(c_1^2,\ldots,c_4^2)-cc^T$, which has zero
diagonal, improves this bound in a way that we can control: for
$C(s):=I_4+s\bigl(\Diag(c_1^2,\ldots,c_4^2)-cc^T\bigr)$,
$$
 \ip{C(s)}G=\sum_{i=1}^4(1+sc_i^2)\,\ell_i^2,
$$
which is nondecreasing in $s$. Hence $s$ should be as large as possible subject to
$C(s)\in\CUT_4$. For $s\geq0$ and $c\geq0$, the off-diagonal entries $-sc_ic_j$ of
$C(s)$ are nonpositive, so the most restrictive triangle inequalities
\eqref{eq:triangle} are those with $\eta_i=\eta_j=\eta_k$, which read
$1-s\,e_{ijk}\geq0$ (with $e_{ijk}$ as in the proof of Lemma~\ref{lem:cut-four}).
Since $e_{123}=P_c$ is the largest of the $e_{ijk}$, the largest admissible value is
$s=1/P_c$, and $C(1/P_c)=C_c$.
\end{remark}

The following lemma is a technical estimate that will be used in the proof of Theorem~\ref{thm:four} to bound $L^2$ in terms of $M^2$.

\begin{lemma}\label{lem:four-scalar}
Let $c$ and $P_c$ be as in Lemma~\ref{lem:cut-four}.  Then
\begin{equation}\label{eq:four-F}
 F(c):=\sum_{i=1}^4\frac1{1+c_i^2/P_c}=\sum_{i=1}^4 {P_c\over P_c+c_i^2}\leq\frac{13}4\,,
\end{equation}
with equality if and only if $c_1=c_2=c_3$ and $c_4=0$.
\end{lemma}

\begin{proof}
Set $q:=c_1^2+c_2^2+c_3^2$, so that
$$q-P_c=\frac12\sum_{1\leq i<j\leq3}(c_i-c_j)^2\geq0.$$  Since
$1-(1+c_i^2/P_c)^{-1}=c_i^2/(P_c+c_i^2)$, we obtain
\begin{align}\label{eq:CS2}
4-F(c)= \sum_{i=1}^4 {c_i^2\over P_c+c_i^2}  \ge \sum_{i=1}^3 
{c_i^2\over P_c+c_i^2} \ge {(c_1+c_2+c_3)^2\over 3P_c+q}
= {q+2P_c\over q+3P_c}\ge {3\over 4}.
\end{align}
Here, for the first inequality we drop the index $i=4$ in the summation, and the second inequality follows using Cauchy-Schwartz inequality in the following way:
$$
\big(\sum_{i=1}^3 c_i\big)^2=\big(\sum_{i=1}^3 \sqrt{P_c+c_i^2} \cdot {c_i\over \sqrt{P_c+c_i^2}}\big)^{2} \le \big(\sum_{i=1}^3 (P_c+c_i^2)\big)\cdot \big(\sum_{i=1}^3 {c_i^2\over P_c+c_i^2}\big)
= (3P_c+q)\cdot \big(\sum_{i=1}^3 {c_i^2\over P_c+c_i^2}\big).
$$
The equality in \eqref{eq:CS2} uses $(c_1+c_2+c_3)^2=q+2P_c$, and the last
inequality in \eqref{eq:CS2} is equivalent to $4(q+2P_c)\geq3(q+3P_c)$, that is,
to $q\geq P_c$.
Equality in \eqref{eq:four-F} forces equality in the three inequalities in \eqref{eq:CS2},
giving $c_4=0$ and $q=P_c$, that is, $c_1=c_2=c_3$.  Conversely, for
$c=(t,t,t,0)$ one has $F(c)=3\cdot\frac34+1=\frac{13}4$.
\end{proof}

We now arrive at the main result of this section, which gives the value of $R_4$ and characterizes the maximizers.

\begin{theorem}\label{thm:four}
For all $x_1,\ldots,x_4\in\R^3$,
\begin{equation}\label{eq:four}
 \sum_{i=1}^4\norm{x_i}\leq\frac{\sqrt{13}}2\,
 \max_{\eps\in\{\pm1\}^4}\Norm{\sum_{i=1}^4\eps_ix_i}\,.
\end{equation}
If $x\neq0$, equality holds in \eqref{eq:four} if and only if, after a
permutation of the indices and sign changes,
\begin{equation}\label{eq:four-equality}
 x_1+x_2+x_3=0,\qquad
 \norm{x_1}=\norm{x_2}=\norm{x_3}=\tfrac34\norm{x_4},\qquad
 x_4\perp x_1,x_2,x_3\,.
\end{equation}
\end{theorem}

\begin{proof}
We may assume $x\neq0$, since \eqref{eq:four} clearly holds for $x=0$; then
$M(x)>0$ by Lemma~\ref{lem:basic}(a). Suppose first that $x_i=0$ for some $i$; by
Lemma~\ref{lem:basic}(c) we may assume $x_4=0$. Then $x':=(x_1,x_2,x_3)\neq0$
satisfies $L(x')=L(x)$ and $M(x')=M(x)$ (the sign $\eps_4$ multiplies the zero
vector), so Lemma~\ref{lem:basic}(b) and Proposition~\ref{prop:easy} give
$L(x)/M(x)=L(x')/M(x')\leq R_3=\sqrt3$, hence
\[
 L(x)\leq\sqrt3\,M(x)<\tfrac{\sqrt{13}}2\,M(x),
\]
strictly, since $3<\tfrac{13}4$ and $M(x)>0$. In particular, if $x\neq0$ attains
equality in \eqref{eq:four}, then $x_i\neq0$ for every $i$.

Assume now $x_i\neq0$ for all $i\in [4]$. Then there exists a nonzero vector $c\in \R^4$ such that $\sum_{i=1}^4c_ix_i=0$.
Up to resigning some $x_i$ one can assume that $c\ge 0$ (by Lemma \ref{lem:basic}(c)) and up to permuting indices one can assume that $c_1\ge c_2\ge c_3\ge c_4\ge 0$. Moreover, $c_2>0$ (since $x_1\ne 0$) and thus $P_c=c_1c_2+c_1c_3+c_2c_3>0$.
Set $w_i:= 1+{c_i^2\over P_c}={P_c+c_i^2\over P_c}$ for $i\in [4]$, so that $\sum_{i=1}^4{1\over w_i}{}=F(c)\le {13\over 4}$ by Lemma \ref{lem:four-scalar}. Moreover, $Gc=0$, $G_{ii}=\ell_i^2$,  and if $C_c\in\CUT_4$ is the matrix from Lemma \ref{lem:cut-four}, we have
\begin{equation}\label{eq:four-structural}
 M^2\geq\ip{C_c}G=\tr G+\frac1{P_c}\Bigl(\sum_ic_i^2G_{ii}-\ip c{Gc}\Bigr)
 =\sum_{i=1}^4w_i\ell_i^2\,.
\end{equation}
We now proceed to upper bounding $L^2$ in terms of $M^2$ using Cauchy-Schwartz inequality:
\begin{align}
    L^2&=\Bigl(\sum_i \ell_i\Bigr)^2 =\Bigl(\sum_i \sqrt{w_i}\,\ell_i\cdot\frac1{\sqrt{w_i}}\Bigr)^2
    \le\Bigl(\sum_i w_i\ell_i^2\Bigr)\Bigl(\sum_i\frac1{w_i}\Bigr)\nonumber\\
    &=F(c)\,\ip{C_c}{G}\le\frac{13}4\,\ip{C_c}{G}\le\frac{13}4\,M^2,\label{eq:four-CS}
\end{align}
where the second inequality is Lemma~\ref{lem:four-scalar} (note that
$\ip{C_c}{G}=\sum_iw_i\ell_i^2\geq0$) and the third one is \eqref{eq:four-structural}.
Hence, this shows that ${L\over M}\le {\sqrt{13}\over 2}$,
which is \eqref{eq:four}.

We consider now the equality case. Let $x\neq0$ attain equality in \eqref{eq:four}.  By the first step all
$x_i\neq0$, and all inequalities in \eqref{eq:four-structural}
and \eqref{eq:four-CS} are equalities.  Since
$\ip{C_c}{G}=\sum_iw_i\ell_i^2>0$, equality in the middle inequality of
\eqref{eq:four-CS} gives $F(c)=\frac{13}4$, i.e., equality in
Lemma~\ref{lem:four-scalar}.  By
Lemma~\ref{lem:four-scalar}, $c=c_1(1,1,1,0)$, so $x_1+x_2+x_3=0$ and
$w=(\frac43,\frac43,\frac43,1)$.  Equality in the Cauchy--Schwarz inequality
means that $w_i\ell_i$ does not depend on $i$, i.e.,
$\ell_1=\ell_2=\ell_3=:\ell$ and $\ell_4=\frac43\ell$.  Then
\eqref{eq:four-structural} gives
$M^2=\sum_iw_i\ell_i^2=4\ell^2+\frac{16}9\ell^2$.  For $j\leq3$, let $\eps$
have $\eps_j=-1$, $\eps_i=1$ for the two other indices $i\leq3$, and
$\eps_4=\pm1$; since $x_1+x_2+x_3=0$,
\begin{equation*}
 M^2\geq\Norm{\sum_i\eps_ix_i}^2=\norm{-2x_j\pm x_4}^2
 =4\ell^2+\tfrac{16}9\ell^2\mp4\ip{x_j}{x_4}=M^2\mp4\ip{x_j}{x_4}\,.
\end{equation*}
Both signs being allowed, $\ip{x_j}{x_4}=0$.  This proves
\eqref{eq:four-equality}.

Conversely, let $x$ satisfy \eqref{eq:four-equality}, with
$\ell:=\norm{x_1}>0$.  If $\eps_1=\eps_2=\eps_3$, then
$\sum_i\eps_ix_i=\eps_4x_4$ has squared norm $\frac{16}9\ell^2$.  Otherwise
exactly one of $\eps_1,\eps_2,\eps_3$, say $\eps_j$, differs from the other
two, $\sum_i\eps_ix_i=2\eps_jx_j+\eps_4x_4$, and its squared norm is
$4\ell^2+\frac{16}9\ell^2=\frac{52}9\ell^2$ by orthogonality.  Hence
$M^2=\frac{52}9\ell^2$, $L=3\ell+\frac43\ell=\frac{13}3\ell$, and
$L^2=\frac{169}9\ell^2=\frac{13}4M^2$, showing equality in \eqref{eq:four}.
\end{proof}

We now show that the configurations \eqref{eq:four-equality} are unique up to the symmetries
of the problem.

\begin{proposition}\label{prop:four-optimizer}
Let
\begin{equation}\label{eq:four-optimizer}
\begin{aligned}
 x^\star_1&=\tfrac3{2\sqrt{13}}(1,0,0), &
 x^\star_2&=\tfrac3{2\sqrt{13}}\bigl(-\tfrac12,\tfrac{\sqrt3}2,0\bigr), \\
 x^\star_3&=\tfrac3{2\sqrt{13}}\bigl(-\tfrac12,-\tfrac{\sqrt3}2,0\bigr), &
 x^\star_4&=\tfrac2{\sqrt{13}}(0,0,1)\,.
\end{aligned}
\end{equation}
Then $M(x^\star)=1$, $L(x^\star)=\sqrt{13}/2$, and
$\norm{\sum_i\eps_ix^\star_i}=1$ exactly when $(\eps_1,\eps_2,\eps_3)\ne \pm (1,1,1)$.
A nonzero $x\in(\R^3)^4$ satisfies \eqref{eq:four-equality} if and
only if $x_i=\kappa\,Ox^\star_i$ $(i\in[4])$ for some $\kappa>0$ and some
orthogonal map $O$ of $\R^3$.
\end{proposition}

\begin{proof}
The configuration $x^\star$ satisfies \eqref{eq:four-equality} with
$\ell=\frac3{2\sqrt{13}}$, and the computation at the end of the proof of
Theorem~\ref{thm:four} gives $M(x^\star)^2=\frac{52}9\ell^2=1$,
$L(x^\star)=\frac{13}3\ell=\frac{\sqrt{13}}2$, and the maximizing sign vectors.
Let now $x\neq0$ satisfy \eqref{eq:four-equality}, so that
$\ell:=\norm{x_1}>0$.  From $x_3=-x_1-x_2$ we get
$\ell^2=2\ell^2+2\ip{x_1}{x_2}$, i.e., $\ip{x_1}{x_2}=-\frac12\ell^2$, and
likewise for the two other pairs in $\{1,2,3\}$.  Together with
$\ip{x_i}{x_4}=0$ and $\norm{x_4}=\frac43\ell$, this shows
$G(x)=\kappa^2G(x^\star)$ with $\kappa:=\frac{2\sqrt{13}}3\ell$.  If two
configurations $x,y$ have the same Gram matrix, then
$\norm{\sum_ia_ix_i}=\norm{\sum_ia_iy_i}$ for all $a\in\R^4$, so
$x_i\mapsto y_i$ extends to a linear isometry from the span of the $x_i$ onto
the span of the $y_i$, and further to an orthogonal map of $\R^3$.  Applied to
$x$ and $\kappa x^\star$ this gives $O$.  The converse is clear, since
\eqref{eq:four-equality} is invariant under orthogonal maps and scaling.
\end{proof}

We end this section with the proof of Theorem~\ref{thm:A}, which follows from the results above.

\begin{proof}[Proof of Theorem~\ref{thm:A}]
By Theorem~\ref{thm:four}, $L(x)\leq\sqrt{13}/2$ whenever $M(x)\leq1$, and
by Proposition~\ref{prop:four-optimizer}, $x^\star$ is feasible with
$L(x^\star)=\sqrt{13}/2$.  Hence $R_4=\sqrt{13}/2$, and
Proposition~\ref{prop:reformulation} gives $\sC(2,4)=1/R_4=2/\sqrt{13}$.
Three coplanar lines making angles of $60^\circ$ with each other, together
with the line perpendicular to their plane, are the image of the lines
$\R x^\star_i$, namely $\R(1,0,0)$, $\R(-1,\sqrt3,0)$, $\R(-1,-\sqrt3,0)$ and
$\R(0,0,1)$, under an orthogonal map $O$ of $\R^3$ (the three lines divide the
half-turn of their plane into three gaps of $60^\circ$).  By
Lemma~\ref{lem:basic}(c), $M(Ox^\star)=1$ and $L(Ox^\star)=R_4$, so $Ox^\star$
attains the maximum in \eqref{eq:def-Rg} and has nonzero vectors; by
Corollary~\ref{cor:extremal-to-quantum}, the sharp measurements with Bloch
axes $Ox^\star_i/\norm{x^\star_i}$ form a most incompatible quadruple.

Conversely, let $A$ be a most incompatible quadruple of observables, with 
$A_i=a_iI+b_i\cdot\sigma$, and let $B$ be a quadruple of sharp observables
with Bloch axes $u_i$, where $b_i=\norm{b_i}u_i$.  By
Lemma~\ref{lem:sharpen}, $\sC(2,4)\leq\sC(B)\leq\sC(A)=\sC(2,4)$, so
$\sC(B)=2/\sqrt{13}$.  For every $k$, the triple $B_{\hat k}$ satisfies
$\sC(B_{\hat k})\geq\sC(2,3)=1/\sqrt3>2/\sqrt{13}$ by
Propositions~\ref{prop:reformulation} and~\ref{prop:easy}, so the second part
of Lemma~\ref{lem:sharpen} shows that every measurement of $A$ is sharp, that
is, $A=B$.  By Lemma~\ref{lem:sharp-duality}, there is $x\in(\R^3)^4$ with
$M(x)\leq1$ and $\sum_i\ip{u_i}{x_i}=1/\sC(B)=R_4$, so that
\begin{equation*}
 \tfrac{\sqrt{13}}2=\sum_i\ip{u_i}{x_i}\leq\sum_i\norm{x_i}=L(x)
 \leq\tfrac{\sqrt{13}}2\,M(x)\leq\tfrac{\sqrt{13}}2\,.
\end{equation*}
Thus $\ip{u_i}{x_i}=\norm{x_i}$ for every $i$, and $x\neq0$ attains equality
in \eqref{eq:four}.  By Theorem~\ref{thm:four} and
Proposition~\ref{prop:four-optimizer}, after a permutation of the indices and
sign changes, $x_i=\kappa\,Ox^\star_i$ for some $\kappa>0$ and some orthogonal
map $O$.  In particular all $x_i$ are nonzero, so $u_i=x_i/\norm{x_i}$, and
the Bloch axes $\R u_i$ of $A$ are, up to a permutation, the lines
$\R Ox^\star_i$: three coplanar lines making angles of $60^\circ$ with each
other and the line perpendicular to their plane.

Finally, let $A$ and $A'$ be two most incompatible quadruples.  A relabelling
of the outcomes of a sharp measurement replaces its Bloch axis $u$ by $-u$.
Hence, by the above, after a permutation of the measurements and relabellings
of outcomes, $A$ and $A'$ have Bloch axes $Ox^\star_i/\norm{x^\star_i}$ and
$O'x^\star_i/\norm{x^\star_i}$ respectively, for some orthogonal maps $O,O'$.
Replacing $O'$ by $O'S$, where $S$ is the reflection fixing
$x^\star_1,x^\star_2,x^\star_3$ and sending $x^\star_4$ to $-x^\star_4$
(which amounts to one more relabelling in $A'$), we may assume that
$R:=O'O^{-1}$ is a rotation.  There is a unitary $U$ of $\C^2$ with
$U(u\cdot\sigma)U^*=(Ru)\cdot\sigma$ for all $u\in\R^3$, and conjugation by
$U$ maps $A$ onto $A'$.
\end{proof}

\begin{remark}\label{rem:four-unique}
The maximizers of \eqref{eq:def-Rg} for $g=4$ are exactly the
configurations obtained from $x^\star$ by an orthogonal transformation of
$\R^3$, a permutation of the indices and sign changes.  Indeed, these
configurations are maximizers by Lemma~\ref{lem:basic}(c).  Conversely, if
$M(x)\leq1$ and $L(x)=\sqrt{13}/2$, then \eqref{eq:four} forces $M(x)=1$ and
equality in \eqref{eq:four}, so by Theorem~\ref{thm:four} and
Proposition~\ref{prop:four-optimizer}, after a permutation of the indices and
sign changes, $x_i=\kappa\,Ox^\star_i$ for some orthogonal map $O$ and
$\kappa=M(x)=1$.  
\end{remark}

\section{Six settings}
\label{sec:six}

In this section we consider the case of six qubit measurements, with $g=6$ and $d=2$. We shall use a different method than the one of Section~\ref{sec:four}. For the case $g=4$ the key idea was using a cut matrix $C_c\in\CUT_4$ constructed from a nonzero vector $c$ in the kernel of the Gram matrix $G(x)$ of a configuration $x\in (\R^3)^4$; this kernel is nontrivial since four vectors in $\R^3$ are linearly dependent, and it is generically one-dimensional.
In the case $g=6$ this kernel is now at least three-dimensional (generically exactly three-dimensional) and the previous strategy does not easily extend. Instead, let $u_i$ denote the unit directions of the vectors $x_i$ (defined precisely below), so that their Gram matrix $U$ lies in the rank-constrained elliptope $\Ell_6^{(3)}$. Then, the idea is now to use a cut matrix of the form $C=(1-\rho)I_6 +\rho\,U$ that lies in the cut polytope $\CUT_6$. As we will show in Lemma \ref{lem:cut6}, we can select $\rho={2\over 3}$ as contraction factor, and this holds for every matrix of the elliptope $\Ell_6$: the rank constraint is not used in the contraction step. It enters instead through the frame operator $B$ defined below, which has rank at most three, see \eqref{eq:frame-CS}.

\medskip 
We first derive the bound that any admissible
contraction factor gives, for an arbitrary number of vectors, and then prove
that the contraction factor $2/3$ is admissible for $g=6$.

For $x\in(\R^3)^g$ write $\ell_i:=\norm{x_i}$, let $u_i:=x_i/\ell_i$ if
$\ell_i>0$ and let $u_i$ be an arbitrary unit vector if $\ell_i=0$.  Let $G=(\ip{x_i}{x_j})_{i,j=1}^g$ and 
$U:=(\ip{u_i}{u_j})_{i,j=1}^g\in\Ell_g^{(3)}$ be the correlation matrix of
the directions $u_i$, and let
\begin{equation*}
 B:=\sum_{i=1}^g\ell_i  {u_i}{u_i}^T=\sum_{i:\,x_i\neq0}\frac{ {x_i}{x_i}^T}{\norm{x_i}}
 \in\Sym^3
\end{equation*}
be the \emph{frame operator} of the directions weighted by the lengths.  It is
positive semidefinite, and
\begin{equation}\label{eq:B-traces}
 \tr B=\sum_i\ell_i=L(x),\qquad
 \tr(B^2)=\sum_{i,j}\ell_i\ell_j\tr\bigl( {u_i}{u_i}^T \cdot  {u_j}{u_j}^T\bigr)
 =\sum_{i,j}\ell_i\ell_j\ip{u_i}{u_j}^2\,.
\end{equation}

We now state the \emph{contraction bound}, relating the maximal signed sum $M(x)$ to the length-sum $L(x)$ and the squared length-sum $Q(x)$, under the hypothesis that a contraction of the correlation matrix of the directions lies inside the cut polytope. We recall that $\Ell_g^{(3)}$ is the set of positive semidefinite matrices with diagonal entries equal to one and rank at most three. 

\begin{theorem}\label{thm:contraction}
Let $g\geq2$, $r:=\min\{3,g\}$, and let $\rho\in[0,1]$ be such that $\rho\le \rho^{(3)}_g$, i.e., 
$$ (1-\rho)I_g+\rho X\in\CUT_g \ \text{ for all } X\in\Ell_g^{(3)}.$$ 
Then, every $x\in(\R^3)^g$ satisfies
\begin{align}
 M(x)^2\;\geq\;(1-\rho)\,Q(x)+\rho\,\tr(B^2),
 \label{eq:contraction-structural} \\
 M(x)^2\;\geq\;\Bigl(\frac{1-\rho}g+\frac\rho r\Bigr)L(x)^2.
 \label{eq:contraction-L}
 \end{align}
Therefore, 
\begin{equation}\label{eq:Rg-ineq}
R_g\leq\Bigl(\frac{1-\rho}g+\frac\rho r\Bigr)^{-1/2}\,.
\end{equation}
\end{theorem}

\begin{proof}
Since $u_i\in\R^3$, the matrix $U=\text{Gram}(u)$ lies in $\Ell_g^{(3)}$ and thus, by the hypothesis,  
$C:=(1-\rho)I_g+\rho U$ belongs to $\CUT_g$.  With $G=\text{Gram}(x_i)$, the duality bound \eqref{eq:one-point} gives
\begin{equation*}
 M(x)^2\geq\ip CG
= \langle (1-\rho)I+\rho  U,G\rangle
=(1-\rho)\tr(G) +\rho \langle U,G\rangle. 
\end{equation*}
This gives \eqref{eq:contraction-structural}, 
since $\tr (G)=\sum_i\ell_i^2=Q(x)$ and
$\langle U,G\rangle =\sum_{i,j}\ip{u_i}{u_j}\ip{x_i}{x_j}=\sum_{i,j}\ell_i\ell_j \ip{u_i}{u_j}^2=\tr(B^2)$ (using  \eqref{eq:B-traces}).

Applying the Cauchy--Schwarz inequality, we obtain 
\begin{equation}\label{eq:CS-Q}
Q(x)=\sum_i\ell_i^2\geq\frac1g(\sum_i\ell_i)^2=L(x)^2/g.
\end{equation}
Since 
$B$ is a $3\times 3$ positive semidefinite matrix 
which is a sum of $g$
rank-one terms, it has at most $r=\min\{3,g\}$ nonzero eigenvalues
$\lambda_1,\ldots,\lambda_r > 0$, and thus
\begin{equation}\label{eq:frame-CS}
 \tr(B^2)=\sum_{k=1}^r\lambda_k^2\geq\frac1r\Bigl(\sum_{k=1}^r\lambda_k\Bigr)^2
 =\frac{(\tr B)^2}r=\frac{L(x)^2}r\,.
\end{equation}
Inserting both estimates (\ref{eq:CS-Q}) and (\ref{eq:frame-CS}) in \eqref{eq:contraction-structural} gives relation 
\eqref{eq:contraction-L}.
Then, the bound on $R_g$ follows from (\ref{eq:contraction-L}) by using the fact that $R_g=\max_{x\ne 0}L(x)/M(x)$.
\end{proof}

We now focus on determining the optimal contraction factor $\rho_g$ for $g=6$.  

\begin{lemma}\label{lem:cut6}
For every $X\in\Ell_6$,
\begin{equation*}
 \tfrac13I_6+\tfrac23X\in\CUT_6.
\end{equation*}
For all $3 \leq g\leq 6$, we have
$$\rho_g=\rho_g^{(3)}=\rho_g^{(2)}=2/3$$
and
\begin{equation}\label{eq:radial-table}
 R_g\leq\frac{3\sqrt g}{\sqrt{2g+3}}.
\end{equation}
\end{lemma}

\begin{proof}
Let $C:=\frac13I_6+\frac23X$.  Its diagonal entries are
$\frac13+\frac23=1$.  By Theorem~\ref{thm:facets}(b) it suffices to check that 
$\langle b, Cb\rangle \geq 1$ 
for all the
vectors $b$ that are obtained from $(1,1,-1,0,0,0)$, $(1,1,1,-1,-1,0)$ and $(2,1,1,-1,-1,-1)$ (as in
\eqref{eq:six-facet-reps}) by permutations and sign changes.  For such a vector $b$,
\begin{equation*}
 \langle b, Cb\rangle=\tfrac13\norm b^2+\tfrac23 \langle b, Xb\rangle \geq \tfrac13\norm b^2,
\end{equation*}
since $\langle b,Xb\rangle\ge 0$ as  $X\succeq0$.  Permutations and sign changes do not alter
$\norm b^2$, which for the three representatives equals $3$, $5$ and $9$.
Hence $\langle b, Cb\rangle \geq 1$ in every case, which shows $C\in \CUT_6$ and  implies   $\rho_6\ge 2/3$.

  By \eqref{eq:rho-monotone},
  $\rho_6\le \rho_6^{(3)}\le \rho_6^{(2)}$ and 
  $\rho_6^{(r)}\le \rho_g^{(r)}$ for $g\le 6$.
By Proposition~\ref{prop:barrier}, $\rho_g^{(2)}\le 2/3$ for $g\ge 3$, which implies the claimed equalities 
$\rho_g=\rho_g^{(3)}=\rho_g^{(2)}=2/3$ for $3\le g\le 6$.

Finally, applying \eqref{eq:Rg-ineq}
with $\rho=2/3$
and $r=3$ gives
$\frac{1-\rho}g+\frac\rho r=\frac1{3g}+\frac29=\frac{2g+3}{9g}$, which gives relation
\eqref{eq:radial-table}.
\end{proof}

For $g=3$ the bound \eqref{eq:radial-table} is $\sqrt3$, the exact value of
Proposition~\ref{prop:easy}. 
Note that for $g=4$ the bound \eqref{eq:radial-table} gives $R_4\le {6\over \sqrt{11}}$; hence  it is not exact, since it is strictly larger than the value $R_4={\sqrt{13}\over 2}$ shown in Theorem \ref{thm:four}.
For $g=6$ the bound reads 
$R_6\le 3\sqrt6/\sqrt{15}=6/\sqrt{10}$. We will show next that it is exact, i.e., that equality $R_6=6/\sqrt{10}$ holds.

To show the inequality $R_6\ge 6/\sqrt{10}$ it suffices to give an explicit construction for vectors $x\in (\R^3)^6$ with $L(x)/M(x)= 6/\sqrt{10}$, which we do in Proposition \ref{prop:tetra} below. In the next result we give structural information on any such optimal configuration $x\in (\R^3)^6$.

\begin{theorem}\label{thm:six}
For all $x_1,\ldots,x_6\in\R^3$, with $L=L(x)$, $Q=Q(x)$ and $M=M(x)$, we have
\begin{equation}\label{eq:six-structural}
 2L^2+3Q\leq9M^2
\end{equation}
and consequently
\begin{equation}\label{eq:six}
 \sum_{i=1}^6\norm{x_i}\leq\frac6{\sqrt{10}}\,
 \max_{\eps\in\{\pm1\}^6}\Norm{\sum_{i=1}^6\eps_ix_i}\,.
\end{equation}
If $x\neq0$, equality holds in \eqref{eq:six} if and only if
\begin{enumerate}[label=\textup{(\roman*)}]
\item $\norm{x_1}=\cdots=\norm{x_6}=:\ell>0$, and
\item the unit vectors $u_i=x_i/\ell$ satisfy
$\norm{\sum_{i=1}^6\eps_iu_i}\leq\sqrt{10}$ for every $\eps\in\{\pm1\}^6$.
\end{enumerate}
In that case, $M(x)=\sqrt{10}\,\ell$, $L(x)=6\ell$, and the unit vectors
form a tight frame of $\R^3$:
\begin{equation}\label{eq:tight-frame}
 \sum_{i=1}^6 {u_i}{u_i}^T=2I_3\,.
\end{equation}
\end{theorem}

\begin{proof}
By Lemma~\ref{lem:cut6}, the factor $\rho=2/3$ satisfies the hypothesis of
Theorem~\ref{thm:contraction} for $g=6$, with $r=3$.  Inequality
\eqref{eq:contraction-structural} and the frame estimate
\eqref{eq:frame-CS} give
\begin{equation*}
 M^2\geq\frac13Q+\frac23\tr(B^2)\geq\frac13Q+\frac23\cdot\frac{L^2}3\,,
\end{equation*}
and multiplying by $9$ gives \eqref{eq:six-structural}.  
Inserting the inequality 
$Q\geq L^2/6$ from \eqref{eq:CS-Q} in \eqref{eq:six-structural} gives
$9M^2\geq\frac12L^2+2L^2=\frac52L^2$, that is, $L^2\leq\frac{18}5M^2$, which
is \eqref{eq:six}. Note that \eqref{eq:six} also follows from \eqref{eq:radial-table} in view of Lemma \ref{lem:basic}(b).

Let us now characterize the equality case. To show necessity of the two conditions, let $x\neq0$ attain equality in \eqref{eq:six}.  The proof of
\eqref{eq:six} is the chain of inequalities
\begin{equation*}
 9M^2\geq3Q+6\tr(B^2)\geq3Q+2L^2\geq\tfrac12L^2+2L^2=\tfrac52L^2\,,
\end{equation*}
and $L^2=\frac{18}5M^2$ says that its two ends coincide, so each of the
three inequalities is an equality.  
Equality in the last inequality, 
$Q\geq L^2/6$, 
means equality in the Cauchy-Schwartz inequality \eqref{eq:CS-Q}
and thus 
 all lengths $\ell_i$ are equal to some $\ell>0$ (since $x\ne 0$), which shows (i).  
Equality $3\tr(B^2)=L^2$ implies equality in the Cauchy-Schwartz inequality in \eqref{eq:frame-CS} with $r=3$; hence $B$ has three positive eigenvalues that are equal to some $\lambda$, and thus $B=\lambda I$  and $\tr(B)=3\lambda$. On the other hand, $B=\ell\sum_{i=1}^6 u_iu_i^T$ and   $\tr(B)=L=6\ell$, this implies $\lambda=2\ell$
and    $B=2\ell I_3$, which gives  
 \eqref{eq:tight-frame}.  Finally
$M^2=\frac5{18}L^2=\frac5{18}\cdot36\ell^2=10\ell^2$, and since
$\sum_i\eps_ix_i=\ell\sum_i\eps_iu_i$ this says
$\max_\eps\norm{\sum_i\eps_iu_i}=\sqrt{10}$, which gives (ii).

Finally, to show sufficiency of the two conditions, let $x$ satisfy (i) and (ii).  Then, $L=6\ell$ and, by (ii),
$M=\ell\max_\eps\norm{\sum_i\eps_iu_i}\leq\sqrt{10}\,\ell$, so
$L/M\geq6/\sqrt{10}$.  Since \eqref{eq:six} gives $L/M\leq6/\sqrt{10}$,
equality holds, and $M=\sqrt{10}\,\ell$; the tight-frame identity then
follows from the necessity part.
\end{proof}

We now exhibit a vector configuration that satisfies the conditions (i) and (ii) above. The six vectors below are the six edge directions of the regular tetrahedron with
vertices $(1,1,1)$, $(1,-1,-1)$, $(-1,1,-1)$, $(-1,-1,1)$; equivalently, they are the
six face diagonals of the cube $[-1,1]^3$, each with the same length.

\begin{proposition}\label{prop:tetra}
Consider the following vectors in $\R^3$, corresponding to the six edges of a regular tetrahedron:
\begin{equation}\label{eq:six-optimiser}
\begin{aligned}
 x_1&=\tfrac1{\sqrt{20}}(1,1,0), &
 x_2&=\tfrac1{\sqrt{20}}(1,-1,0), &
 x_3&=\tfrac1{\sqrt{20}}(1,0,1), \\
 x_4&=\tfrac1{\sqrt{20}}(1,0,-1), &
 x_5&=\tfrac1{\sqrt{20}}(0,1,1), &
 x_6&=\tfrac1{\sqrt{20}}(0,1,-1)\,.
\end{aligned}
\end{equation}
Then $\norm{x_i}=1/\sqrt{10}$ for all $i$, the unit directions satisfy
$\sum_i u_iu_i^T=2I_3$, and the $64$ squared signed-sum norms
$\norm{\sum_i\eps_ix_i}^2$ take the value $1/5$ for $24$ sign vectors,
$3/5$ for $16$ and $1$ for $24$.  In particular $M(x)=1$ and
$L(x)=6/\sqrt{10}$, so $x$ attains equality in \eqref{eq:six}.
\end{proposition}
\begin{proof}
The vectors are explicit, so the reader can easily verify the formulas in the statement.
\end{proof}

\begin{corollary}\label{cor:R6}
  We have $R_6=6/\sqrt{10}=3\sqrt{10}/5$, attained at \eqref{eq:six-optimiser}.
\end{corollary}

\begin{proof}
Theorem~\ref{thm:six} gives $R_6\leq6/\sqrt{10}$ and
Proposition~\ref{prop:tetra} gives a feasible configuration with
$L=6/\sqrt{10}$.
\end{proof}

\begin{remark}\label{rem:six-unique}
Theorem~\ref{thm:six} characterises the equality cases by the two
conditions (i) and (ii) but does not classify them.  We do not know whether
every configuration satisfying (i) and (ii) is obtained from
\eqref{eq:six-optimiser} by an orthogonal transformation, a permutation and sign changes. We leave this as an open question.  This is in contrast with the case
of four settings, where the optimal configuration is unique up to these
symmetries (Remark~\ref{rem:four-unique}), and consequently so is the
most incompatible quadruple (Theorem~\ref{thm:A}).
\end{remark}

We now have all the ingredients to prove Theorem~\ref{thm:B}, stated in the introduction.

\begin{proof}[Proof of Theorem~\ref{thm:B}]
By Proposition~\ref{prop:reformulation} and Corollary~\ref{cor:R6},
$\sC(2,6)=1/R_6=\sqrt{10}/6$.  The six vectors of \eqref{eq:six-optimiser}
are nonzero, so by Corollary~\ref{cor:extremal-to-quantum} the
sharp measurements with Bloch axes $u_i=x_i/\norm{x_i}$, which span the six
lines $\R(1,\pm1,0)$, $\R(1,0,\pm1)$, $\R(0,1,\pm1)$, form a most
incompatible sextuple.
\end{proof}

\section{Conclusion and open questions}\label{sec:conclusion}

In this work, we have found in Theorems~\ref{thm:A} and~\ref{thm:B} the incompatibility index of the most incompatible four and, respectively, six dichotomic qubit observables. Moreover, in the case $g=4$ we have characterized the configuration with three equiangular coplanar measurements and an additional perpendicular one as the essentially unique maximally incompatible choice. On the technical side, our methods come from optimization:
the upper bounds are obtained from certificates coming from the polyhedral structure of the cut polytope and from its containment (after scaling) of its semidefinite natural approximation, the elliptope. 

One important question left open by our results is the equality case in Theorem~\ref{thm:B}: Is every maximally incompatible sextuple of lines congruent to the
six edge directions of a regular tetrahedron?
The argument used for Theorem~\ref{thm:A} applies to every $g\geq2$, and Lemmas~\ref{lem:sharpen}
and~\ref{lem:sharp-duality} show that the most
incompatible $g$-tuples are exactly the sharp measurements along the lines
$\R x_i$ of a maximizer $x$ of \eqref{eq:def-Rg}, whose vectors are all
nonzero; moreover $\sC(2,g)$ is strictly decreasing in $g$.  For $g=6$, by
Theorem~\ref{thm:six}, these are the sharp measurements whose unit Bloch
vectors satisfy $\norm{\sum_i\eps_iu_i}\leq\sqrt{10}$ for all
$\eps\in\{\pm1\}^6$.

\begin{figure}[!htb]
\centering
\includegraphics[width=0.4\textwidth]{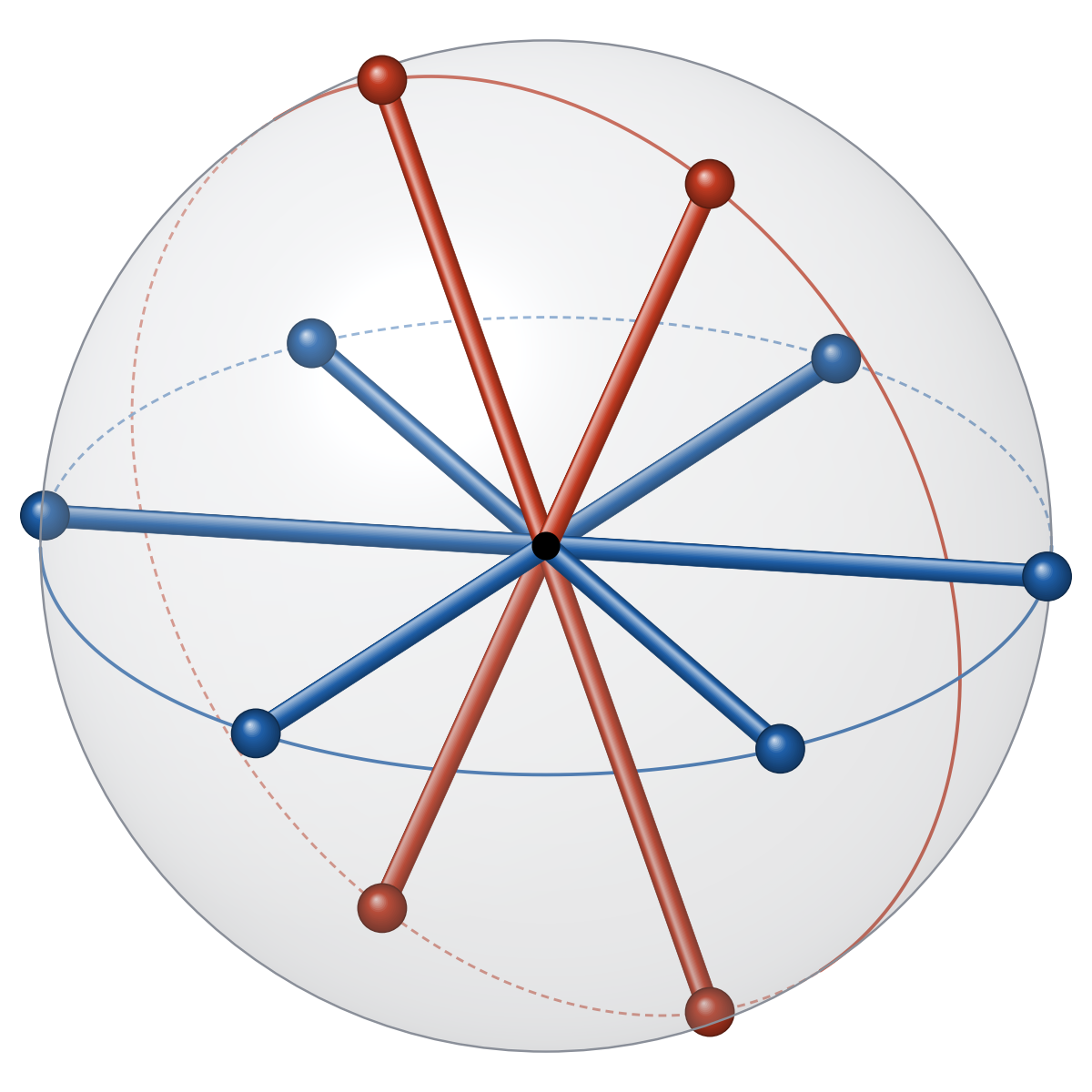}
\caption{Bloch
axes of the conjectured most incompatible quintuple of sharp qubit
measurements (numerical maximizer of \eqref{eq:def-Rg} for $g=5$).}
\label{fig:g5}
\end{figure}

This work also leaves open the intermediate value $g=5$. 
Our results give $\sqrt{13}/2=R_4<R_5\leq3\sqrt5/\sqrt{13}\approx1.8605$
by \eqref{eq:radial-table}, while a numerical search yields $R_5\approx1.844454$, i.e.,
$\sC(2,5)\approx0.542166$, in agreement with \cite[Table~I]{bavaresco2017most}.
The numerical maximizer is much less symmetric than for $g=4,6$: three coplanar measurements and the other two in a perpendicular plane, see Figure~\ref{fig:g5}.

Observe that the full inequality description of $\CUT_5$ is known:
 the facets of $\CUT_5$ are given by the hypermetric inequalities $\ip{b}{Cb}\ge 1$ arising from the vectors $b=(1,1,-1,0,0)$ and $b= (1,1,1,-1,-1)$ by permuting the coordinates and changing the signs of some of them; up to the common sign of $b$, these are $40$ triangle and $16$ pentagonal inequalities, thus $56$ in total (see \cite[Section~30.6]{deza1997geometry}). How to exploit this fact for computing the exact value of $R_5$ remains unclear.  
 
Finally, let us point out that 
the certificates for $g=4$ and $g=6$ are of a different nature: the matrix $C_c\in \CUT_4$ is built
from a kernel vector of $G$ and certified by triangle inequalities, while the matrix 
$\frac13I_6+\frac23U\in\CUT_6$ is a universal contraction certified by hypermetric
inequalities.  Neither idea transfers to the other setting: the contraction only gives
$R_4\leq6/\sqrt{11}$, and for $g=6$ the kernel of $G$ is generically
three-dimensional. It would be interesting to find a uniform proof for the two settings discussed in this paper: Is there a natural rule $G\mapsto W$, defined on all Gram
matrices of rank at most three, that provides a cut matrix witness $W$ and proves Theorems~\ref{thm:A}
and~\ref{thm:B} at once? Such a uniform proof method could determine $R_5$, or other unknown values of $R_g$, or at least give interesting upper bounds on these quantities. 

\bibliography{refs}
\bibliographystyle{alpha}

\end{document}